\documentclass[twoside,twocolumn,9pt]{extarticle}
\usepackage[left=1.5cm, right=1.5cm, top=1.785cm, bottom=2.0cm]{geometry}
\usepackage[super,sort&compress,comma,numbers]{natbib}
\usepackage{graphicx}
\usepackage{tikz}
\usepackage{multirow}
\usepackage{rotating}
\usepackage{amsmath}
\usepackage{textcomp}
\usepackage{amsfonts}
\usepackage[colorlinks=false, linktocpage=false]{hyperref}
\hypersetup{
  linkcolor=black,
  citecolor=black,
}
\usepackage{xcolor}
\usepackage{xspace}
\usepackage{caption}
\usepackage{siunitx}
\usepackage{float}
\usepackage{subfig}
\usepackage{soul}
\usepackage{mhchem}

\graphicspath{{./figs/}{./figs_main/}{./figures/loss_curves/}{./figures/drawn/}}
\newcommand{\bpy}{2,2$'$-bipyridine\xspace}
\newcommand{\rubpy}{[Ru(2,2$'$-bipyridine)]\xspace}
\newcommand{\kcm}{~kcal\,mol$^{-1}$\xspace}
\definecolor{amber}{rgb}{1.0, 0.50, 0.0}

\title{\LARGE\textbf{
Methanol to dihydrogen conversion catalyzed by \rubpy: 
 DFT insights into the stereoelectronic flexibility of the substrate-bound complex
}}
\author{Jyotsna Rapolu\textit{$^{a}$},
        Roopshree Banchode\textit{$^{a}$}
        and
        Shampa Raghunathan$^{\ast}$\textit{$^{a}$}\\
        $^{a}$\'{E}cole Centrale School of Engineering, Mahindra University, Hyderabad 500043, India\\
        \texttt{shampa.raghunathan@mahindrauniversity.edu.in}}
\date{}

\begin{document}

\maketitle

\begin{abstract}
The catalytic conversion of methanol for clean hydrogen
release is a promising route toward sustainable
energy generation, although availability of
catalysts based on
tunable bidentate molecular frameworks is limited.
Herein, we presented a pyridine-ligated ruthenium-based catalyst
that was minimalist and facilitated the complete
conversion of methanol to carbon dioxide and
three equivalents of molecular hydrogen.
Density functional theory was employed
to identify and analyze intermediates
and corresponding transition states,
pointing to a metal-ligand cooperative mechanism.
Furthermore, natural bond orbital analysis demonstrated
that the planar-to-nonplanar distortion of the
cis-bipyridyl--Ru framework upon substrate binding was
originated from underlying stereoelectronic donor-acceptor
interactions that activated the catalyst--substrate complex
relative to the bare catalyst. This activation was further
corroborated by intrinsic bond orbital analysis,
which captured the continuous orbital reorganization
and localized electron flow along the reaction coordinate.
The activated Ru(0)--bipyridine catalyst was shown to
generate molecular hydrogen directly as well as through
water-mediation.
H$_2$ release from the intermediate Ru-dihydride complex
was energetically demanding as it was located at the
lowest-energy minimum on the reaction profile.
This theoretical work showed that
low-valent ruthenium center with 
a modular bipyridyl framework
can deliver catalytic activity on par with
structurally complex pincer systems,
highlighting their potential as effective
catalysts for hydrogen production.
\end{abstract}

\section{Introduction}
Over time, the global move towards sustainable energy has
intensified the search for clean and efficient energy carriers.
Continued reliance on fossil fuels\cite{armaroli2011legacy}
is incompatible with long term energy sustainability
considering its limited
availability and impact on the
greenhouse effect\cite{change2007intergovernmental}.
As a promising alternative, hydrogen has been considered a
clean energy carrier due to its high energy density and
the production of only water as a byproduct when used in
fuel cell combustion
processes\cite{crabtree2004hydrogen,schueth2011chemical}.
Despite its possible environmental advantages, ongoing issues
with efficient production, safe storage, and transportation
prevent it from being widely adopted\cite{crabtree2005challenges}.
Consequently, significant research efforts have been put into
the design of molecular hydrogen carriers capable of
releasing hydrogen under mild conditions\cite{yadav2012liquid}.
In this regard, methanol has become a promising option for
hydrogen storage because of its favorable physicochemical
and practical advantages \cite{olah2018beyond}.
Methanol is a feasible liquid hydrogen carrier due to its high
hydrogen content (12.6 wt\%), handling efficiency and easy
conversion to the existing fuel infrastructure\cite{sen2020carbon}.
Conventional methanol reforming technologies including
steam reforming of methanol\cite{palo2007methanol,shabaker2003aqueous}
and autothermal reforming generally carried out at
elevated temperatures \SIrange{200}{300}{\degreeCelsius}
\cite{slowik2024hydrogen,cortright2002hydrogen}.
However, these processes are energy-consuming and less
suitable for small-scale or portable hydrogen production systems.

To overcome these limitations, recent catalytic strategies have
focused on aqueous-phase methanol dehydrogenation under
substantially milder conditions.
Compared to other methods,
this low-temperature strategy provides more
energy saving and convenient process for hydrogen production
\cite{morton1988molecular,boddien2011efficient,nielsen2011efficient,kass2009ruthenium},
especially, when coupled with metal-ligand cooperative catalyst
system\cite{nielsen2013low}. Methanol dehydrogenation is an
accessible approach to hydrogen production, specifically suited
for portable energy systems and fuel cells\cite{navarro2007hydrogen}.

\begin{figure}[!htpb]
    \centering
     \includegraphics[width=0.47\textwidth]{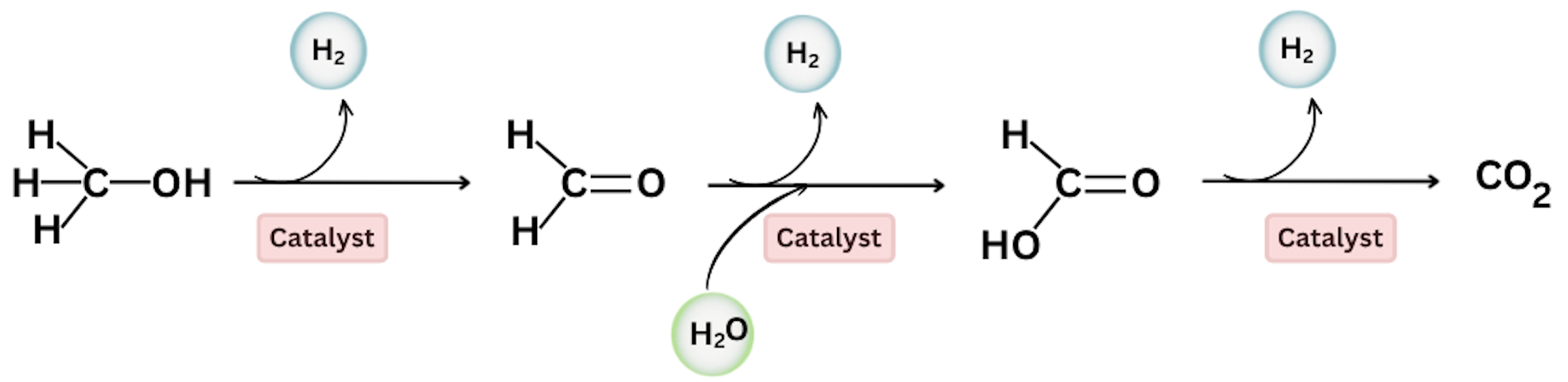}
    \caption{Three-step mechanism of methanol dehydrogenation.}
    \label{fig:three_step}
\end{figure}

Conversion of methanol into dihydrogen occurs through the
three-step mechanism, where each step produces one molecule
of H$_2$ (see Figure~\ref{fig:three_step})\cite{nielsen2013low}.
The reaction series starts with the catalytic breakdown of
methanol into formaldehyde and one molecule of H$_2$.
Subsequently, formaldehyde forms methanediol intermediate
in the presence of water and produces a second molecule
of H$_2$ and formic acid. The sequence terminates when
formic acid further dehydrogenated to produce one more
molecule of hydrogen and CO$_2$ \cite{grasemann2012formic}.

While these chemical transformations are energetically
favorable, they require controlled activating and breaking
of C--H and O--H, which demand a selective and efficient catalyst.
Traditional ruthenium-based transition metal complexes have
shown high activity in inducing such dehydrogenation
processes\cite{alsabeh2014ruthenium,zhang2005facile}.
Recently, Beller and co-workers reported the efficient
catalytic dehydrogenation of methanol in water with
ruthenium pincer complexes under basic conditions,
producing three equivalents of hydrogen per methanol
molecule at practical temperature and pressures
\cite{nielsen2013low}.

Among the transition metals, ruthenium has
proven to be the most effective for hydrogen production
from methanol. When the same PNP pincer framework is
placed on Fe, Ru and Ir, and further tested in aqueous methanol
under strongly basic conditions at 91--94~$^{\circ}$C,
the Ru complexes sustain by far the highest productivity,
reaching more than 350,000 turnovers over 24 days with
the highest hydrogen yield of the series \citep{nielsen2013low}.
The Fe analogue operates at a comparable rate but
deactivates much sooner, with fewer than 10,000 turnovers
\citep{alberico2013selective}, and the Ir analogue is both
slower and less productive, with roughly
2,000 turnovers \citep{prichatz2017iridium}.

Most homogeneous ruthenium catalysts reported to date for
converting (aqueous) methanol into
H$_2$ and CO$_2$ feature multidentate ligand frameworks,
such as PNP pincer complexes and
[Ru(trop$_2$dad)] systems, whose activity often depends on high base
loadings or on carefully tuned metal ligand
cooperativity\cite{rodriguez2013homogeneous,nielsen2013low,sinha2018dft,deZwart2022}.
These findings motivated us to ask whether comparable bond
activation chemistry can be achieved with a structurally
minimal catalytic system defined by a low-valent metal
center with few coordinated donors, 
where a single ligand 
supports the catalytic function. Low-valent, low-coordinate
transition-metal centres are of particular interest in
small-molecule activation because the combination of an
electron-rich metal and a sterically accessible, coordinatively
unsaturated site lowers the barrier to substrate binding
and bond cleavage \cite{taylor2019low,power1989stable}.
Reduction to the zero-valent state is a recurring strategy
for unlocking this reactivity:
two-coordinate $d^{10}$ complexes of Ni(0), Pd(0) and Pt(0),
such as Ni(NHC)$_2$ and Pd(P$^t$Bu$_3$)$_2$, are isolable
and readily undergo oxidative addition, which underpins
their widespread catalytic use
\cite{otsuka1976tertiary,taylor2019low,arduengo1994low}.
More recent work has extended this concept to linear
3$d$ transition-metal complexes in which reduction to the monovalent
and zerovalent states enables bond-activation steps that
two-coordinate M(II) species cannot achieve \citep{casnati2025linear},
and to low-oxidation-state metalates in catalysis \citep{landaeta2024low}.
Ru(0) extends this approach to the 4$d$ series, where stronger
metal-ligand and metal-hydride bonding is accompanied by
well-established C--H and O--H activation chemistry in
alcohol dehydrogenation. Mechanistic studies of these systems
indicate that hydrogen release depends on the combined behaviour
of the metal and its ligand, and that ligand-based
redox or
proton-accepting sites can
play a decisive role \cite{sinha2018dft,deZwart2022,sinha2018solvent}.
We therefore selected \bpy (bpy) as the partner ligand
because it is a compact bidentate nitrogen donor whose
low-lying $\pi^{*}$ orbitals can accept electron density
from a reduced metal. 
The Ru(0)-bpy fragment thus serves as a minimal computational
model for probing how metal-centred reactivity and
ligand participation combine to govern hydrogen
production from methanol.

In this work, density functional theory (DFT)
is used to study
the stepwise reaction process of methanol
dehydrogenation (see Figure~\ref{fig:three_step})
catalyzed by \rubpy complex. 
A low-valent
ruthenium bipyridyl complex is found to adopt a square-planar
geometry similar to that reported for
Ru(0) nitrosyl PNP pincer complexes
\cite{fogler2013ru}.
With metal-ligand cooperativity, the present catalyst can
efficiently mediate methanol dehydrogenation via a
plausible three-step mechanism, that was not reported earlier.
Natural bond orbital (NBO) analysis reveals that
substrate binding gives rise to pronounced
stereoelectronic donor-acceptor interactions that
drive the planar-to-nonplanar distortion of the
cis-bipyridyl--Ru framework, electronically activating
the catalyst--substrate complex compared to the bare catalyst.
This activation is further complemented by
intrinsic bond orbital (IBO) analysis, that
tracks the smooth, continuous evolution of the
localized orbitals across the stationary points
along the reaction coordinate.
Both end-points of a transition state
are verified by intrinsic reaction
coordinate (IRC) calculations.
The activation barriers
are found to be in the moderate range.
Ru-dihydride is the lowest-energy
intermediate in the electronic energy landscape,
which makes H$_2$ release energetically demanding
either directly or via solvent-mediation.
Moving beyond typical pincer ligands, this study demonstrates
that tunable bidentate frameworks achieve
metal-ligand cooperation (MLC)
via substrate binding, and
are activated for methanol dehydrogenation.

\section{Methods}
All quantum mechanical calculations were performed using
density functional theory (DFT) as implemented in the
Gaussian 16 software package\cite{g16}.
The geometries of the reactants, intermediates and transition
states were optimized by employing BP86\cite{becke1988density}, 
B3LYP functionals\cite{becke1993density} with the
def2SVP and def2TZVP basis sets\cite{weigend2005balanced}
applied to all atoms. Frequency analyses were performed
at the same theoretical level to characterize the
stationary points, with minima showing no imaginary frequencies
and transition states exhibiting one imaginary frequency along
the reaction coordinate.
To ensure proper connectivity between transition states
and their corresponding reactants and products,
intrinsic reaction coordinate (IRC) calculations were
conducted\cite{fukui1981path}.
All Cartesian coordinates 
are provided in Section 2 of the Supporting Information.
Furthermore, natural bond orbital (NBO)\cite{reed1985natural}
and intrinsic bond orbital (IBO) \cite{knizia2013intrinsic}
analyses were conducted to gain a deeper insight into the
bonding characteristics.
These analyses provide insights
into the redistribution of electron density during
hydride transfer and proton migration steps, helping to
clarify the role of the metal center and the ligand
framework in the catalytic process. To assess the robustness
of the computed mechanism, the reaction pathway was evaluated
using three levels of theory: BP86/def2SVP, B3LYP/def2SVP, and B3LYP/def2TZVP.  
IBOs were constructed using PBE/def2SVP level of theory
and animations can be found as Supplementary Videos.

\section{Results and Discussion}
This section begins by illustrating metal-ligand cooperativity
using methanol as the substrate and \rubpy as the catalyst
supported by NBO analysis data.
Reaction energies calculated using various theoretical approaches for
methanol to dihydrogen formation are discussed in the following sections.
Geometrical parameters (especially those surrounding the Ru centre involving
bond-cleavage and bond-formation) of
transition states are given along the
reaction pathways.

\subsection{Metal-ligand cooperativity in presence of methanol}
\begin{table*}[!ht]
\centering
\caption{Natural bond orbital (NBO) analyses of 
         bare catalyst \textbf{1}, and
         three representative structures from \ce{CH3OH}
         activation process by catalyst \textbf{1}
         named as \textbf{2A}, \textbf{2B}, and \textbf{2C}.
         NBO occupancies, energies (eV), shapes, and
         atomic/orbital (s, p, d) contributions for
         donor (HOMO-3 to HOMO) and
         acceptor (LUMO to LUMO+3)
         lone-pair (LP), bonding (BD), and antibonding (BD*)
         $\sigma$/$\pi$ orbitals at BP86/def2SVP level.
         Refer Figure~\ref{fig:pl2npl}(a) for atom numbering.
         }
\label{tab:nbo_rucat}
\vspace{-0.3cm}
\small
{\renewcommand{\arraystretch}{1.4}
\begin{tabular}{|c|l|c|c|c|c|c|c|}
\hline
 & \textbf{NBO} & 
   \textbf{Description} & \textbf{Occupancy} & \textbf{Energy} & \textbf{Shape} & \textbf{Contribution} & \textbf{(s,p,d) Occupancy} \\ \hline

\multirow{10}{*}{\rotatebox[origin=c]{90}{\textbf{Bare catalyst (1)}}}
& LUMO + 3 & BD* (1) Ru 1 - N2  & 0.0499    &  2.3720 
& \shortstack{{Ru: $d_{x^2-y^2}$}\\ {N: $p_y$}} & \shortstack{{Ru1: 78.46\%}\\{N2: 21.54\%}} 
& \shortstack{{Ru1 (s): 39.09\%; (d): 60.47\%}\\{N2 (s): 26.98\%; (p): 73.02\%}} \\ \cline{3-8}

& (degenerate) & BD* (1) Ru 1 - N13 & 0.0499    &  2.3720 
& \shortstack{{Ru: $d_{x^2-y^2}$}\\ {N: $p_y$}} & \shortstack{{Ru1: 78.46\%}\\{N13: 21.54\%}} 
& \shortstack{{Ru1 (s): 39.09\%; (d): 60.47\%}\\{N13 (s): 26.98\%; (p): 73.02\%}} \\ \cline{2-8}

& LUMO + 2 & BD* (2) C5 - C6  & 0.3620      & -0.1186 
& $p_z$ - $p_z$ & \shortstack{{C5: 48.41\%}\\{C6: 51.59\%}} 
& \shortstack{{C5 (p): 99.96\%}\\{C6 (p): 99.96\%}} \\ \cline{3-8}

& (degenerate) & BD* (2) C9 - C10 & 0.3620  & -0.1186 
& $p_z$ - $p_z$ & \shortstack{{C9: 51.59\%}\\{C10: 48.41\%}} 
& \shortstack{{C9 (p): 99.96\%}\\{C10 (p): 99.96\%}} \\ \cline{2-8}

& LUMO + 1 & BD* (2) C3 - C4 & 0.3021       & -0.2419 
& $p_z$ - $p_z$ & \shortstack{{C3: 49.54\%}\\{C4: 50.46\%}} 
& \shortstack{{C3 (p): 99.96\%}\\{C4 (p): 99.95\%}} \\ \cline{3-8}

& (degenerate) & BD* (2) C11 - C12 & 0.3021 & -0.2419 
& $p_z$ - $p_z$ & \shortstack{{C11: 50.46\%}\\{C12: 49.54\%}} 
& \shortstack{{C11 (p): 99.95\%}\\{C12 (p): 99.96\%}} \\ \cline{2-8}

& {LUMO} & BD* (2) C8 - N13 & 0.6848        & -1.4533 
& $p_z$ - $p_z$ & \shortstack{ { C8: 64.93\%} \\ {N13: 35.07\%}} 
& \shortstack{{C8 (p): 99.92\%}\\{N13 (p): 99.96\%}} \\ \cline{3-8}

& (degenerate)  & BD* (2) N2 - C7 & 0.6848  & -1.4533 
& $p_z$ - $p_z$ & \shortstack{{N2: 35.07\%}\\{ C7: 64.93\%}} 
& \shortstack{{N2 (p): 99.96\%}\\{C7 (p): 99.92\%}} \\  \cline{2-8}\cline{2-8}

& {HOMO} & LP Ru1 & 1.9892             & -3.3584 
& $d_{z^2}$ & 100\% 
& (s): 21.76\% (d): 77.74\% \\  \cline{2-8} 

& HOMO - 1 & LP Ru1 & 1.7159           & -3.4629 
& $d_{xz}$ & 100\% 
& (d): 100\% \\  \cline{2-8}

& HOMO - 2 & LP Ru1 & 1.3845           & -3.7200 
& $d_{yz}$ & 100\% 
& (d): 99.96\% \\  \cline{2-8}

& HOMO - 3 & LP Ru1 & 1.9481           & -4.2030 
& $d_{x^2-y^2}$ & 100\% 
& (d): 99.72\% \\  \hline

\multirow{10}{*}{\rotatebox[origin=c]{90}{\textbf{Catalyst + MeOH (2A)}}} 
& LUMO + 3 & BD* (2) C5 - C6 & 0.3582       & 0.0625 
& $p_z$ - $p_z$ & \shortstack{{C5: 48.80\%}\\{C6: 51.20\%}} 
& \shortstack{{C5 (p): 99.96\%}\\{C6 (p): 99.96\%}} \\ \cline{2-8}

& LUMO + 2 & BD* (2) C11 - C12 & 0.2962     & 0.0272 
& $p_z$ - $p_z$ & \shortstack{{C11: 50.16\%}\\{C12: 49.84\%}} 
& \shortstack{{C11 (p): 99.95\%}\\{C12 (p): 99.96\%}} \\ \cline{2-8}

& LUMO + 1 & BD* (2) C3 - C4 & 0.2991       & -0.0182 
& $p_z$ - $p_z$ & \shortstack{{C3: 50.33\%}\\{C4: 49.67\%}} 
& \shortstack{{C3 (p): 99.96\%}\\{C4 (p): 99.96\%}} \\ \cline{2-8}

& {LUMO} & BD* (2) C8 - N13 & 0.6748        & -1.0944 
& $p_z$ - $p_z$ & \shortstack{{C8: 63.86\%}\\{N13: 36.14\%}}
& \shortstack{{C8 (p): 99.93\%}\\{N13 (p): 99.95\%}} \\ \cline{2-8}

& {HOMO} & LP C7 & 1.0310              & -3.1546 
& $p_z$ & 100\% 
& (p): 100\% \\ \cline{2-8}

& HOMO - 1 & LP Ru1 & 1.7320           & -3.2955 
& $d_{xz}$ & 100\% 
& (d): 99.70\% \\ \cline{2-8}

& HOMO - 2 & LP Ru1 & 1.3980           & -3.5391 
& $d_{yz}$ & 100\% 
& (d): 98.51\% \\ \cline{2-8}

& HOMO - 3 & LP Ru1 & 1.9025           & -4.1619 
& $d_{xy}$ & 100\% 
& (d): 97.78\% \\ \hline

\multirow{10}{*}{\rotatebox[origin=c]{90}{\textbf{Catalyst + MeOH (2B)}}}
& LUMO + 3 & BD* (2) C3 - C4 & 0.2969       & -0.3719 
& $p_z$ - $p_z$ & \shortstack{{C3: 49.76\%}\\{C4: 50.24\%}} 
& \shortstack{{C3 (p): 99.96\%}\\{C4 (p): 99.95\%}} \\  \cline{2-8}

& LUMO + 2 & BD* (2) C11 - C12 & 0.3003     & -0.4236 
& $p_z$ - $p_z$ & \shortstack{{C11: 50.39\%}\\{C12: 49.61\%}} 
& \shortstack{{C11 (p): 99.95\%}\\{C12 (p): 99.96\%}} \\  \cline{2-8}

& LUMO + 1 & BD* (1) Ru1 - N13 & 0.5499     & -1.1415 
& \shortstack{{Ru: $d_{z^2}$}\\ {N: $p_x$}} & \shortstack{{Ru1: 69.59\%}\\{N13: 30.41\%}} 
& \shortstack{{Ru1 (d): 95.97\%}\\{N13 (s): 27.34\% ; (p): 72.66\%}} \\  \cline{2-8} 

& {LUMO} & BD* (2) C8 - N13 & 0.6741        & -1.6337 
& $p_z$ - $p_z$ & \shortstack{{C8: 64.83\%}\\{N13: 35.17\%}}
& \shortstack{{C8 (p): 99.92\%}\\{N13 (p): 99.95\%}} \\ \cline{2-8} 

& {HOMO} & LP  C7 & 1.0344             & -3.5361 
& $p_z$ & 100\% 
& (p): 100\% \\  \cline{2-8}

& HOMO - 1 & LP Ru1 & 1.7409           & -3.7287 
& $d_{xz}$ & 100\% 
& (d): 99.57\% \\  \cline{2-8}

& HOMO - 2 & LP Ru1 & 1.4206           & -4.0466 
& $d_{yz}$ & 100\% 
& (d): 99.49\% \\ \cline{2-8} 

& HOMO - 3 & LP Ru1 & 1.9375           & -4.5892 
& $d_{x^2-y^2}$ & 100\% 
& (d): 96.68\% \\ \hline

\multirow{10}{*}{\rotatebox[origin=c]{90}{\textbf{Catalyst + MeOH (2C)}}}
& LUMO + 3 & BD* (2) C3 - C4 & 0.2729       & 0.0884 
& $p_z$ - $p_z$ & \shortstack{{C3: 51.66\%}\\{C4: 48.34\%}} 
& \shortstack{{C3 (p): 99.90\%}\\{C4 (p): 99.93\%}} \\ \cline{2-8}

& LUMO + 2 & BD* (2) C9 - C8 & 0.3185       & -0.2672 
& $p_z$ - $p_z$ & \shortstack{{C9: 48.99\%}\\{C8: 51.01\%}} 
& \shortstack{{C9 (p): 99.95\%}\\{C8 (p): 99.96\%}} \\ \cline{2-8}

& LUMO + 1 & BD* (2) C11 - C10 & 0.3522     & -0.4078 
& $p_y$ & \shortstack{{C11: 49.46\%}\\{C10: 50.54\%}} 
& \shortstack{{C11 (p): 99.96\%}\\{C10 (p): 99.96\%}} \\ \cline{2-8}

& {LUMO} & BD* (2) N13 - C12 & 0.56711      & -1.7929 
& $p_z$ - $p_z$ & \shortstack{{N13: 36.81\%}\\{C12: 63.19\%}}
& \shortstack{{N13 (p): 99.96\%}\\{C12 (p): 99.90\%}} \\ \cline{2-8} 

& {HOMO} & LP Ru1 & 1.8995             & -4.0716 
& $d_{yz}$ & 100\% 
& (d): 99.61\% \\ \cline{2-8}

& HOMO - 1 & LP Ru1 & 1.7029           & -4.2079 
& $d_{xz}$ & 100\% 
& (d): 99.75\% \\ \cline{2-8}

& HOMO - 2 & LP Ru1 & 1.9727           & -4.2781 
& $d_{z^2}$ & 100\% 
& (d): 99.77\% \\ \cline{2-8}

& HOMO - 3 & BD (1) Ru1 - C7 & 1.5513  & -4.4311 
& \shortstack{{Ru: $d_{x^2-y^2}$}\\ {C: $p_z$}} & \shortstack{{Ru1: 39.41\%}\\{C7: 60.59\%}} 
& \shortstack{{Ru1 (s): 45.40\%; (d): 53.45\%}\\{C7 (p): 95.64\%}} \\ \hline

\end{tabular}
}

\end{table*}

 \begin{figure*}[!htpb]
    \centering
      \subfloat[]{\includegraphics[width=0.48\linewidth,angle=0]{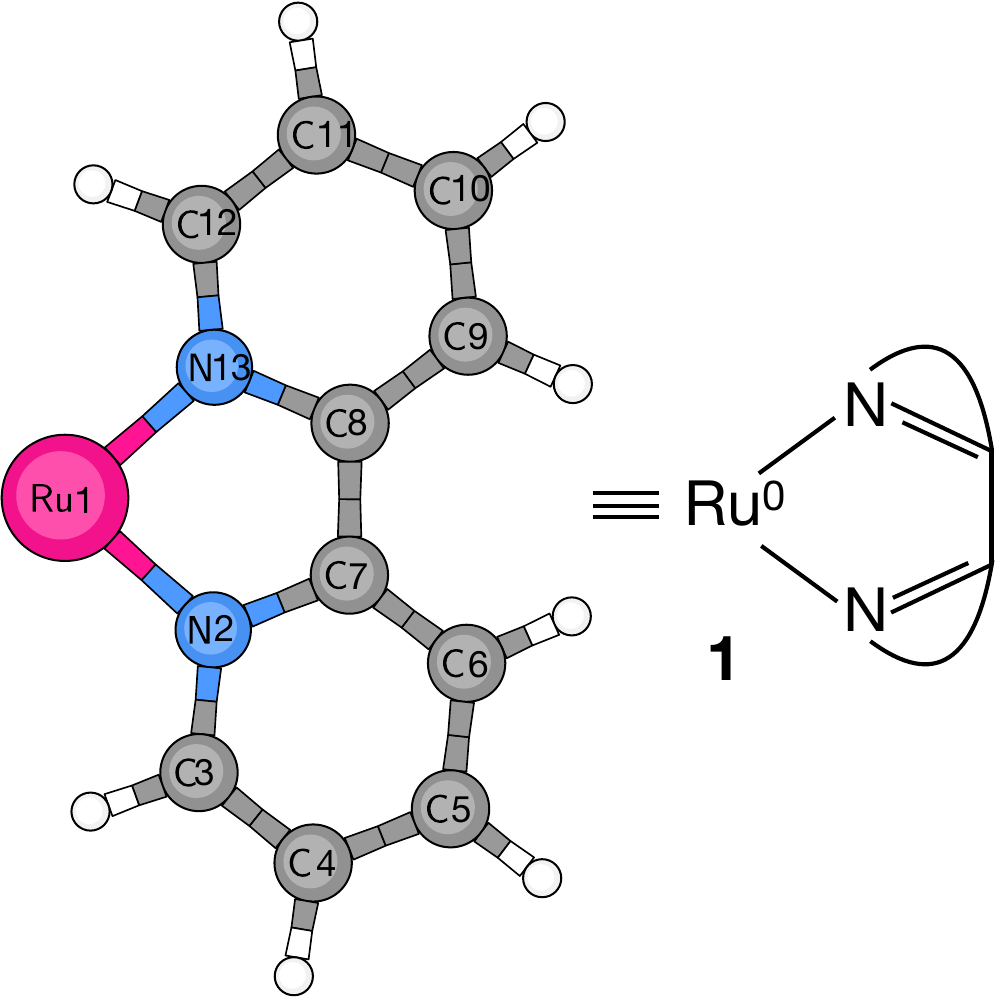}}\hspace{0.1cm}
      \subfloat[]{\includegraphics[width=0.50\linewidth,angle=0]{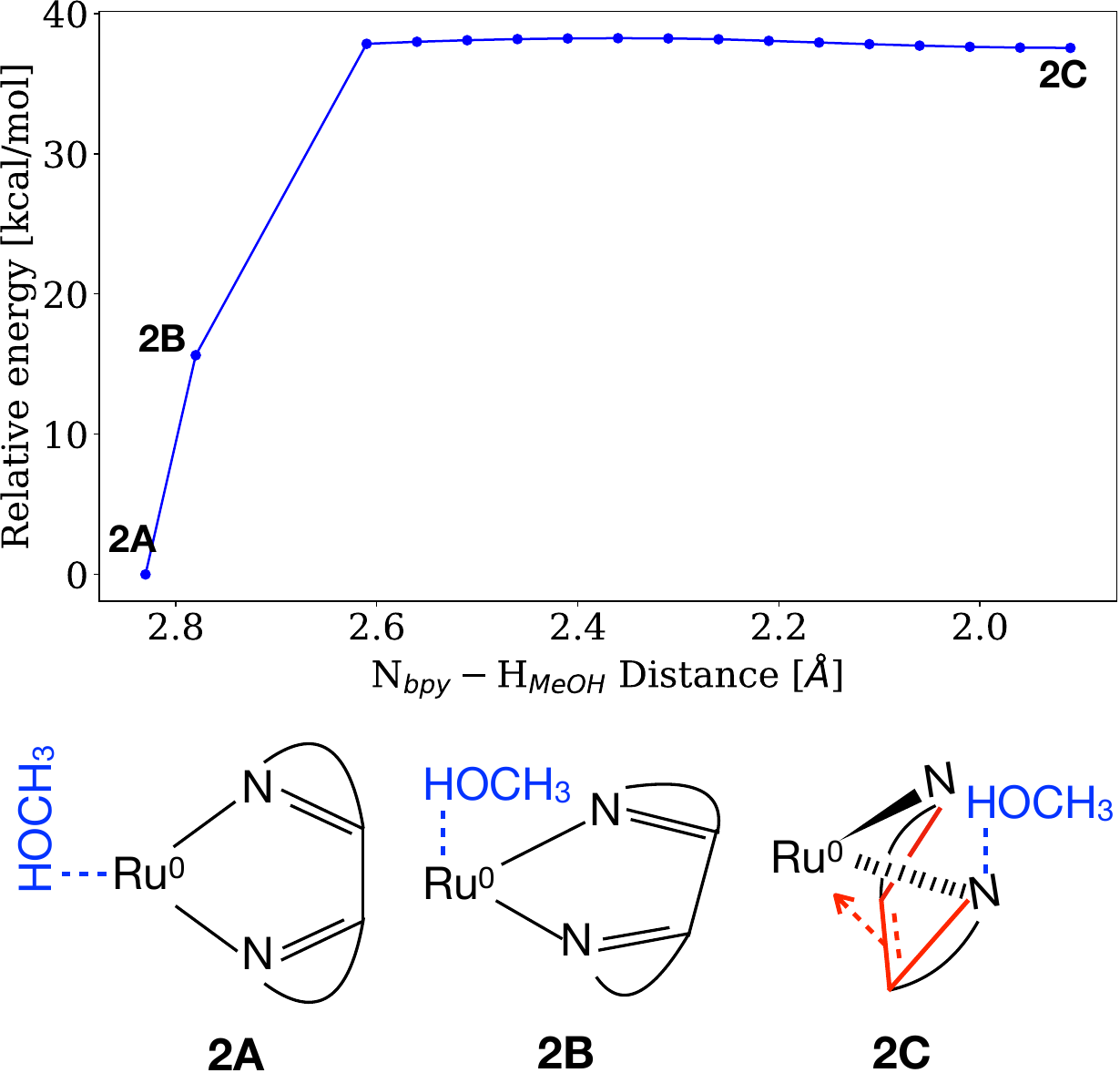}}

       \subfloat[]{\includegraphics[width=0.99\linewidth,angle=0]{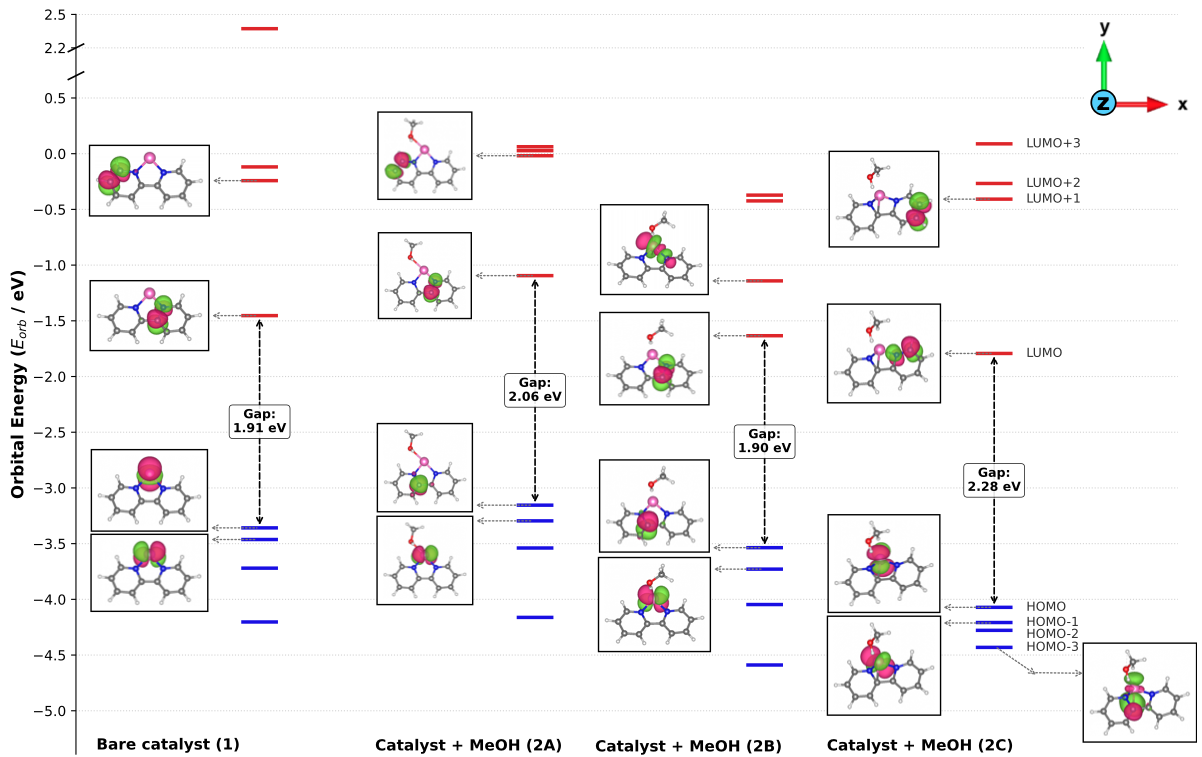}}
        \caption{
            (a)
            Atom-numbering of bare \rubpy catalyst {\bf 1},
            (b)
            PES scan of the distance between the H of methanol (MeOH)
            and one of the N atoms of the \rubpy catalyst at
            BP86/def2SVP level of theory.
            The nonplanar MeOH--coordinated complex {\bf 2B}
            lies at $\sim$ 15\kcm higher in energy than
            that of the planar complex {\bf 2A}, and
            (c)
            relevant molecular orbitals plots (contours are drawn at 0.04 au). 
            For remaining orbitals, see Figure S1 of the Supporting Information.
        }
    \label{fig:pl2npl}
 \end{figure*}
From the potential energy surface (PES) scan of the H of MeOH
and one of the N atoms of the \bpy distance,
three representative structures are selected. They are depicted
in Figure 2(b) as {\bf 2A}, {\bf 2B} and {\bf 2C}.
In \textbf{2A}, \ce{CH3OH} approaches the bare \rubpy catalyst \textbf{1}
and coordinates to the Ru center in a head-on fashion without
perturbing the planarity of the complex.
Conversely, in \textbf{2B}, \ce{CH3OH} adopts a side-on orientation
above the \rubpy scaffold, directing its hydroxyl (O--H) proton
toward the Ru center.
Finally, in \textbf{2C}, the side-on-oriented \ce{CH3OH} molecule is
ideally positioned
with its C--H hydride directed toward Ru and O--H proton toward N
to facilitate metal--ligand cooperative proton--hydride transfer.
Naturally, the question arises how does the stereoelectronic flexibility
brings up such an arrangement?
To understand this behavior, we performed NBO analysis,
and the highest-energy occupied (donor) and lowest-energy
unoccupied (acceptor) NBOs are
illustrated in Figure~\ref{fig:pl2npl}(c).

NBO and second-order perturbation theory analyses of the Fock
matrix elucidate key 
donor-acceptor interactions\cite{reed1988intermolecular}.
The disruption of the catalyst's planarity upon substrate engagement
along with the overall stereoelectronic effects
of this interaction, is discussed using
nature of orbitals and their energies. 
For each donor ($i$) and acceptor ($j$),
the stabilization energy $E^{(2)}$
is calculated as \cite{reed1988intermolecular}:
\begin{equation}
E^{(2)} = \Delta E_{ij} = q_i \frac{F(i,j)^2}{\varepsilon_j - \varepsilon_i}
\end{equation}

\noindent where $q_i$ is the donor orbital occupancy,
$\varepsilon_i$ and $\varepsilon_j$ are the diagonal
elements (orbital energies),
and $F(i,j)$ is the off-diagonal NBO Fock matrix element.

In the NBO framework, donor-acceptor interactions correspond
to charge transfer from occupied Lewis-type orbitals
(lone pairs or $\sigma$/$\pi$ bonds)
into vacant non-Lewis orbitals
($\sigma ^{*}$/$\pi ^{*}$ antibonding orbitals).
In the catalytic systems, discussed here,
{\bf 1}, {\bf 2A}, {\bf 2B} and {\bf 2C},
NBO analysis identifies the
principal donor orbitals as lone pairs localized on the
Ru $d_{xz}$ and $d_{yz}$ orbitals (HOMO-1 and HOMO-2)
while the primary acceptor orbital is the antibonding
$\pi^*_{p_z\text{--}p_z}$ orbital (LUMO) of
the N13--C8 bond;
except for the catalytic system {\bf 2C} where the
primary acceptor orbital turns to be
the $\pi^*_{p_z\text{--}p_z}$ orbital (LUMO) of
the N13--C12 bond.
The high $E^{(2)}$ value (19.74\kcm) associated with
this donor--acceptor orbital-pair (HOMO-1 \& LUMO)
indicates strong electronic stabilization
of donor-acceptor interactions in {\bf 2C}.
At the same time, the catalytic system {\bf 2C}
loses the Ru $d_{yz}$ lone pair to
$\pi^*_{p_z\text{--}p_z}(\mathrm{N13\text{--}C12})$
antibonding orbital interaction representing
metal-to-ligand $\pi$-back-donation
with $E^{(2)}$ values ranging from 8.0--12.0\kcm,
that occurred in {\bf 1--2B}.
Thus, back-donation pattern is shifted in {\bf 2C}
where the LUMO laying on the other ring
accounting to mismatch of orbital symmetry, leading to a change in planarity.
For $E^{(2)}$ values
contributing towards the key donor-acceptor interactions,
see Figure S1 of the Supporting Information.

Geometrical comparison of catalyst system {\bf 1} and
{\bf 2C} highlights the conversion of a planar structure
to a nonplanar geometry, see Figure~\ref{fig:pl2npl}(b).
Table~\ref{tab:nbo_rucat} gives NBO analyses of
structures {\bf 1}, {\bf 2A}, {\bf 2B} and {\bf 2C}
in detail, performed at BP86/def2SVP level of theory.
NBO study reveals that Ru1--C7 bond is formed by
$\sim$39\% of Ru contribution and $\sim$61\% C7 contribution.
The new Ru1--C7 bond in the {\bf 2C} system is the primary
center for planarity loss.
A striking feature of the localized Ru1--C7
$\sigma$-bond (occupancy: $1.55123~e^-$) is the
non-traditional hybridization of the Ru orbital,
which comprises $\sim$45\% $s$-character and $\sim$53\% $d$-character;
whereas 
the C7 utilizes pure $p$-orbital ($\sim$96\%)
to form a $\sigma$-bond with Ru.
NBO hybridization analysis shows that the Ru center engages
an $sd$-hybridized orbital (comprising valence $s$ and $d_{x^2-y^2}$ character)
to form a $\sigma$-bond with the $p_y$ orbital of C7
due to the reduction of local molecular symmetry within
the rigid, near-planar framework
(see HOMO-3 donor orbital in the Figure~\ref{fig:pl2npl}(c)).

To validate this localized Lewis description amidst pronounced
geometric distortion, the total non-Lewis contribution was
quantified at only $2.412\%$ ($3.47325$ out of $144$ valence electrons),
well below the standard $5\%$ threshold.
Thus, over $97.5\%$ of the valence electron density is captured by
the natural Lewis structure. Furthermore,
comparing total Wiberg Bond Indices (WBI) against overlap-weighted
NAO bond orders highlights the impact of angular strain on
metal--ligand bonding. While the ruthenium center retains a
substantial total WBI valency of $2.9120$--reflecting intact
covalent and dative electron sharing across its coordination
sphere--its overlap-weighted NAO bond order drops
sharply to $1.4915$, consistent with severe bond-bending
strain ($37.1^\circ$) and asymmetric $\mathrm{Ru1\text{--}N2}$ ($20.4^\circ$)
versus $\mathrm{Ru1\text{--}N13}$ ($13.0^\circ$) deviations.
Correspondingly, the less strained $\mathrm{N13}$ donor maintains
higher total bond indices ($\mathrm{WBI} = 3.4994$; $\mathrm{NAO} = 2.5594$)
and better orbital alignment
than the more severely
bent $\mathrm{N2}$ arm ($\mathrm{WBI} = 3.1787$; $\mathrm{NAO} = 2.4071$).

Overall, these NBO metrics reveal how the catalyst--MeOH precursor complex ({\bf C})
is stereoelectronically primed for subsequent
Noyori-type metal--ligand cooperative transfer hydrogenation.
Rather than remaining a rigid spectator during substrate binding,
the ligand framework accommodates MeOH engagement through asymmetric
geometric bending and metal-to-ligand $\pi$-back-donation.
This targeted charge redistribution electronically buffers the
strained Ru center while modulating the electronic environment
of the flanking nitrogen arms of \bpy,
setting the stage for cooperative proton--hydride transfer in the
ensuing catalytic steps.

\subsection{Formation of precursor complex}
The proposed precursor complex is formed
through the association of
ruthenium catalyst \rubpy and the substrate methanol.
The bpy ligand occupies cis position, which stabilizes the
metal center and allows methanol to bind at the vacant axial sites
\cite{kaes2000bipyridine}.
Similar reactivity has been observed for transition metal complexes
with functionalized bipyridine ligands for
transfer dehydrogenation as well as acceptorless dehydrogenation
catalysis reactions
\cite{budweg2020catalytic,garg2024mechanistic,czaikowski2024metal}.
 The precursor complex experiences
 a rearrangement of the coordination environment
 surrounding the metal center (see Figure~\ref{fig:pl2npl}(b)).

The catalytic dehydrogenation of methanol was explored
through a three-step mechanism, given in
Figure~\ref{fig:ts23}, and 
Figures~\ref{fig:ts56}--\ref{fig:ts78}.
Related potential energy
surfaces (PESs) are illustrated in
(Figure~\ref{fig:catpes}).

\subsection{Dehydrogenation of methanol to formaldehyde}
\begin{figure}[!htpb]
    \centering
     \includegraphics[width=0.47\textwidth]{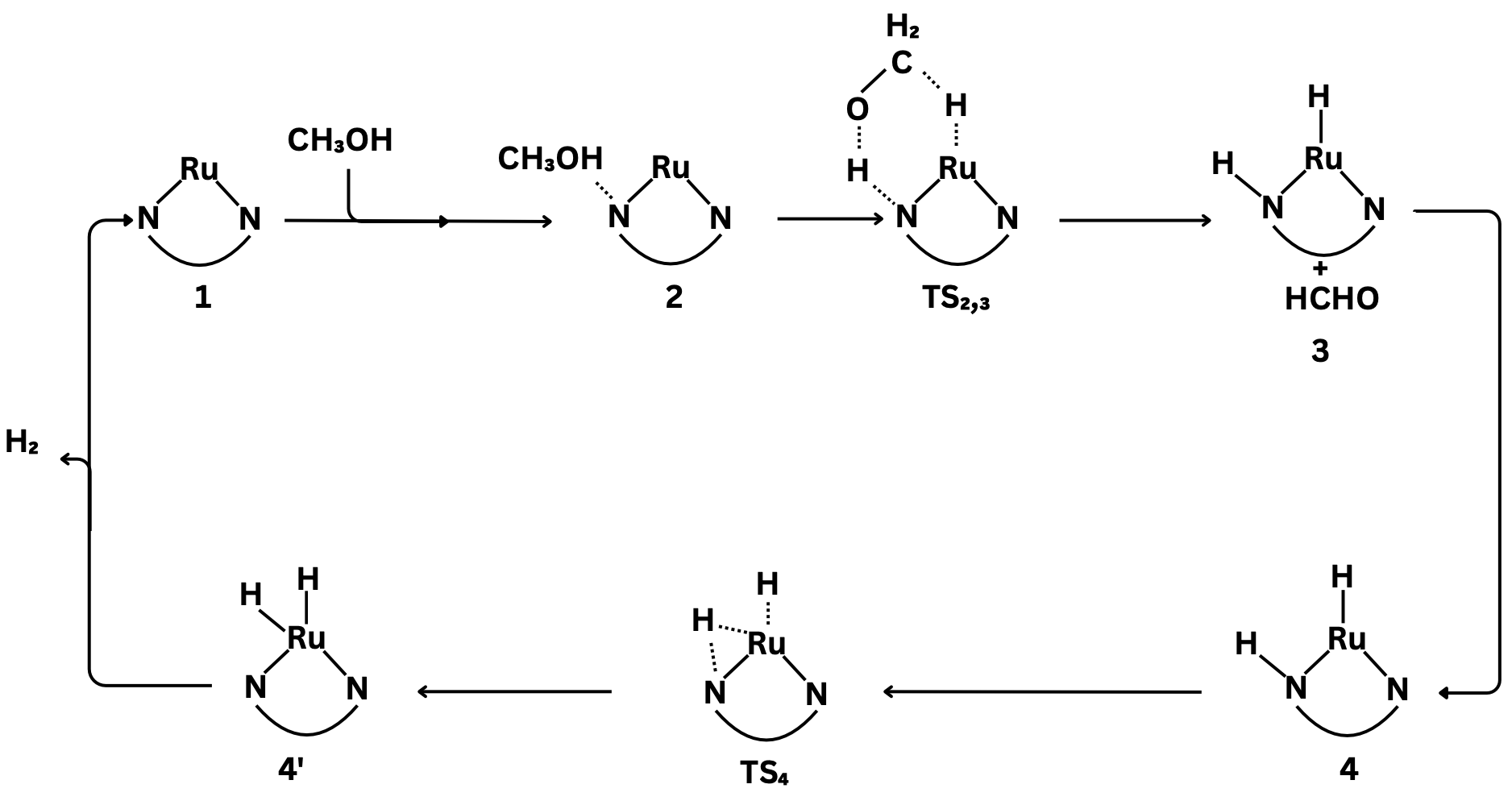}
    \caption{Catalytic cycle 1 for methanol dehydrogenation mediated
             by a \rubpy complex, showing the sequence of intermediates
             and transition states leading to formaldehyde and H$_2$ formation.}
    \label{fig:ts23}
\end{figure}

Figure~\ref{fig:ts23} depicts dehydrogenation of methanol to formaldehyde
which is the 1$^{st}$ step of the three-step mechanism.
The reaction starts by methanol coordination to the
catalyst \textbf{1} leading to the precursor complex \textbf{2}.
Two consecutive steps are involved
at every substrate dehydrogenation step of the overall reaction.
The first step is concerted hydride and proton transfer,
wherein a hydrogen atom from the hydroxyl group migrates
to a nearby acceptor site--the nitrogen
atom of the bipyridyl ligand,
and a hydrogen atom from
methyl group shifts to ruthenium center.
This leads to the formation of the Ru--H/N--H motif,
ultimately resulting to the intermediate \textbf{4}
and a formaldehyde molecule through $\mathbf{TS_{2,3}}$.
The second step is releasing the first molecular hydrogen
from this intermediate \textbf{4},
thereby regenerating the active catalyst \textbf{1} and
enabling the next cycle of dehydrogenation to occur.

Importantly, the hydrogen (proton/hydride) transfer does not directly
result in H$_2$ release.
The proton initially accepted by the ligand nitrogen
subsequently migrates toward the ruthenium center,
leading to the formation of a metal-dihydride species \textbf{4$'$} 
through the transition state $\mathbf{TS_{4}}$ that later releases
molecular hydrogen. 
The $\mathbf{TS_{4}}$ energy barriers
at BP86/def2SVP,
B3LYP/def2SVP, and
B3LYP/def2TZVP are
16.43, 15.92, and 16.08\kcm 
respectively. 
This behavior is consistent across all
three steps of the mechanism and was verified
through IRC pathways and IBO analyses.

The selective hydrogen transfer can be explained by the
concept of MLC 
\cite{khusnutdinova2015metal,barrios2013pnn,rauch2020metal}.
In these systems, the ligand and metal have distinct roles
yet work together in bond activation. The nitrogen atom in the
bipyridyl ligand acts as a base and accepts protons.
This process helps transfer the protic hydrogen from the O--H bond,
which is more acidic and naturally polarized.
In our study, apparently methanol delivers the proton.
In contrast,
the C--H bond of the methyl group is less polarized.
Nevertheless, it can still
undergo hydride transfer to the metal center. The available $d$ orbitals
of ruthenium stabilize the newly formed hydride species.
This differentiation between proton and hydride transfer is an
important feature of cooperative catalytic systems where
proton transfer occurs at the ligand,
while hydride transfer takes place at the metal.
Recent theoretical study by \citeauthor{khusnutdinova2015metal}
highlights how crucial this MLC is for
alcohol activation, where pincer ligands were used to facilitate
proton and hydride separation. Similar functionality was shown to deliver
in the present work
with simpler, pyridine based coordination, offering
alternative route.\\

\begin{figure*}[t]
    \centering
    \begin{tikzpicture}
        \node[anchor=south west, inner sep=0] (base) at (0,0) {
            \includegraphics[width=\textwidth]{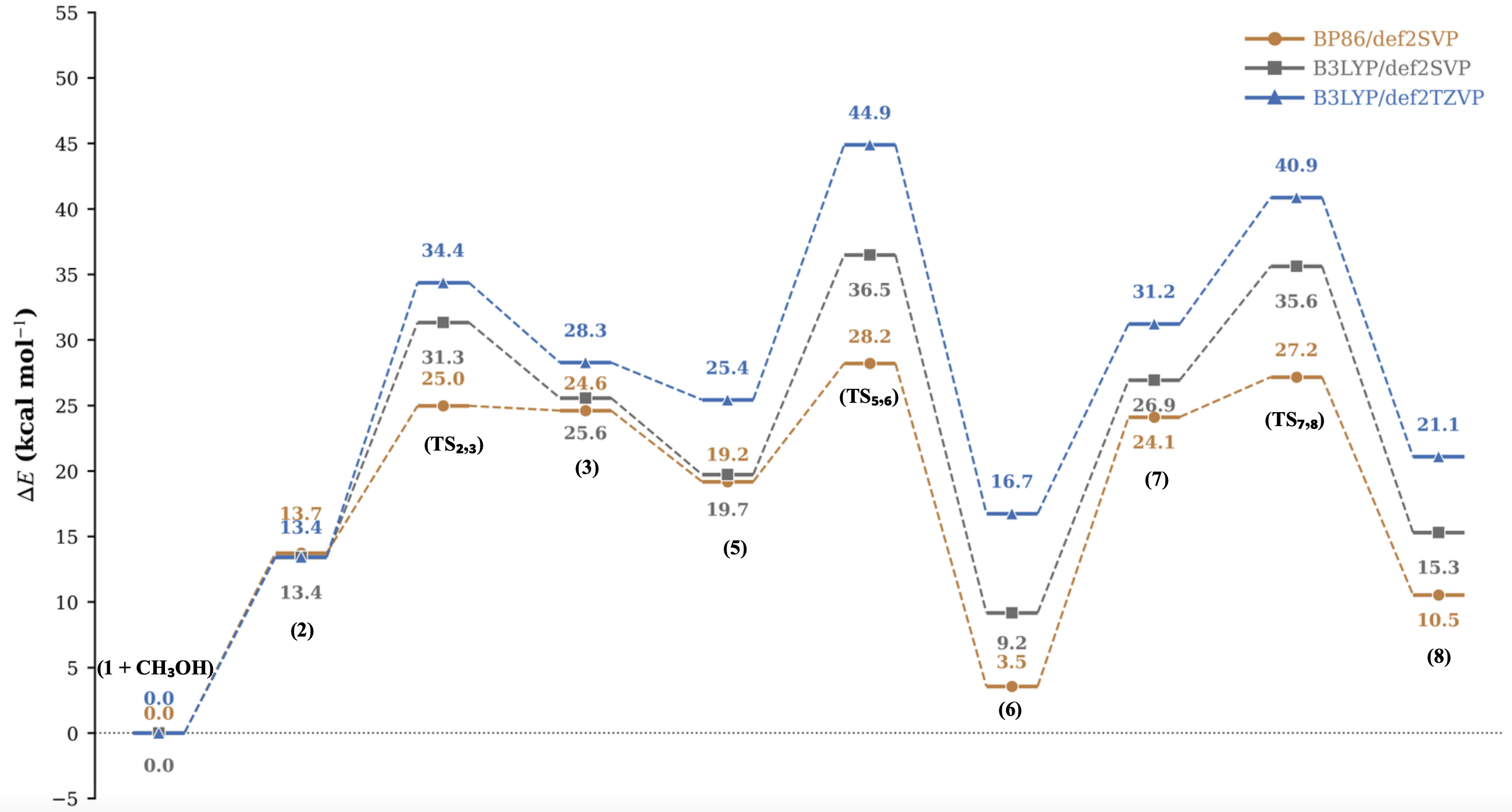}
        };
        \begin{scope}[x={(base.south east)}, y={(base.north west)}]
            \node[anchor=north west, inner sep=0] at (0.24, 0.94) {
                \includegraphics[width=0.12\textwidth]{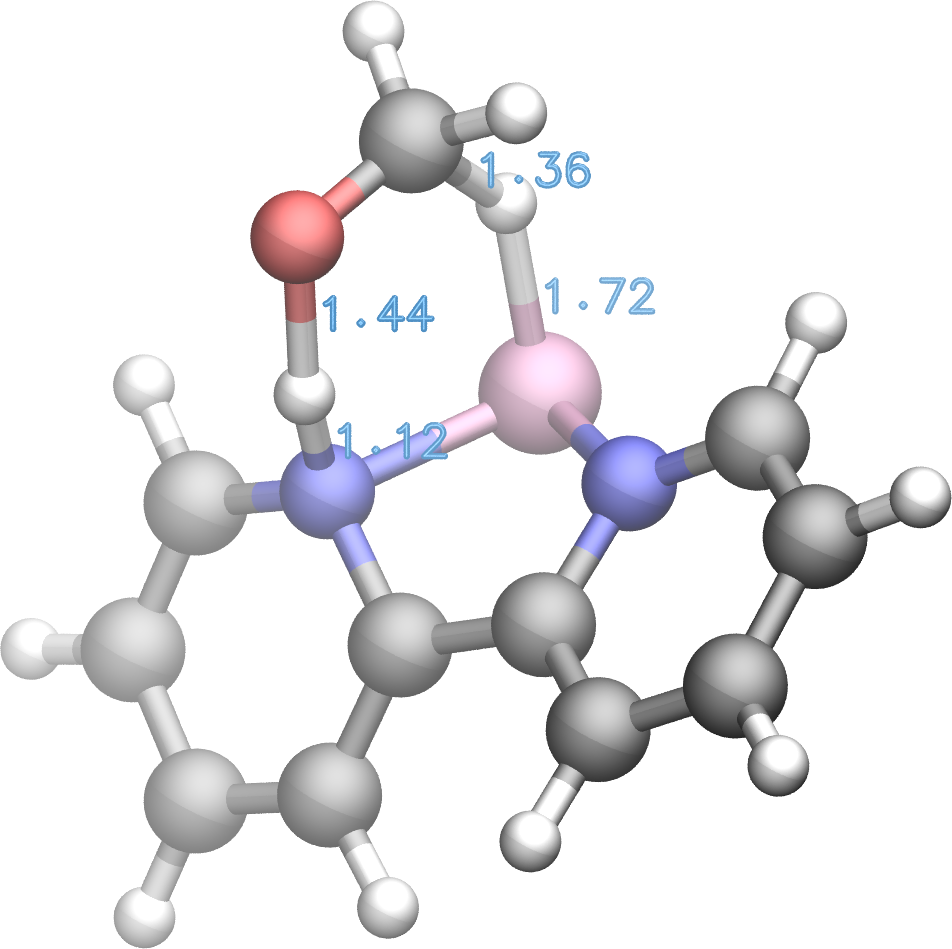}
            };
            \node[anchor=north east, inner sep=0] at (0.72, 0.99) {
                \includegraphics[width=0.12\textwidth]{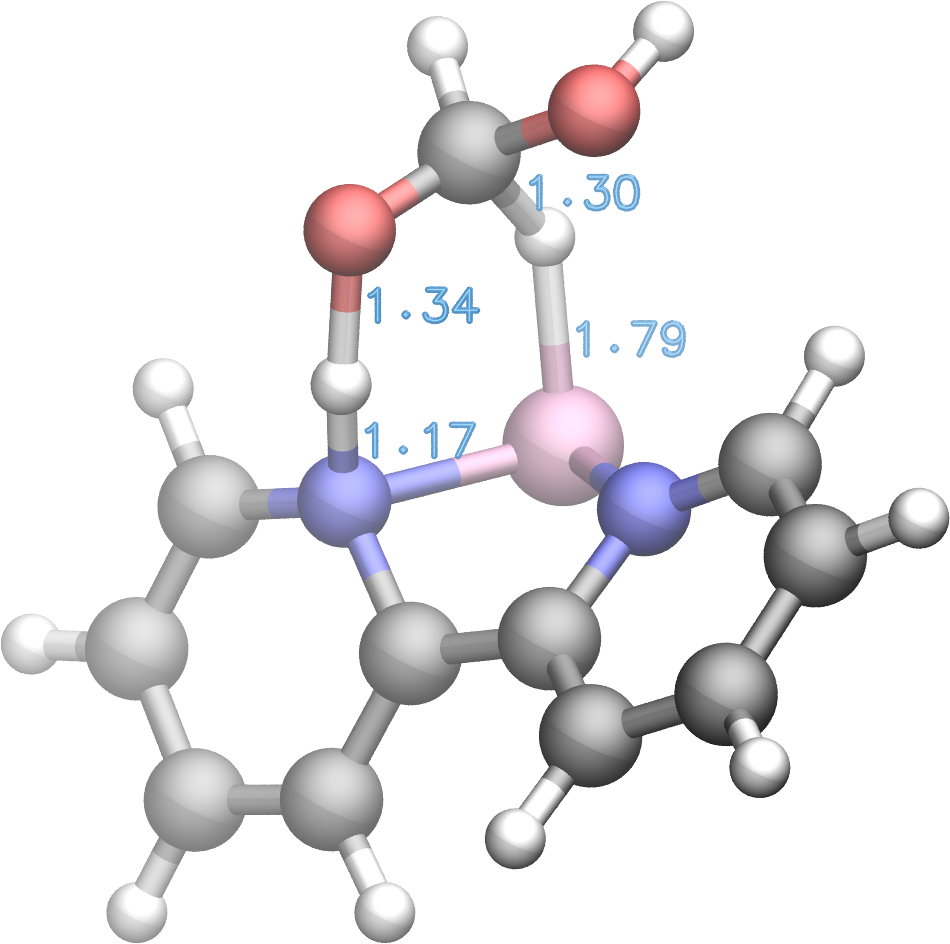}
            };
            \node[anchor=south east, inner sep=0] at (0.90, 0.20) {
                \includegraphics[width=0.12\textwidth]{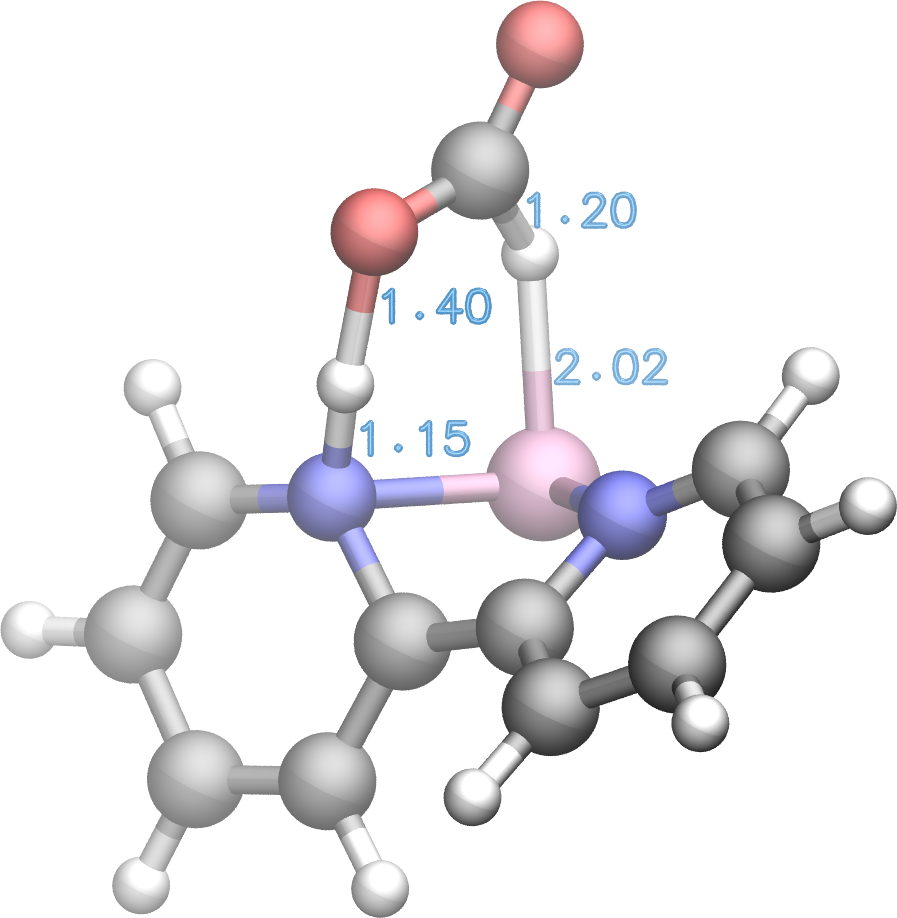}
            };
        \end{scope}
    \end{tikzpicture}
    \caption{Potential energy surfaces (PESs) of
         methanol dehydrogenation steps:
         dehydrogenation of methanol to formaldehyde,
         dehydrogenation of methanediol to formic acid, and
         dehydrogenation of formic acid to carbon dioxide
         catalyzed by the \rubpy complex computed at
         BP86/def2SVP, B3LYP/def2SVP and B3LYP/def2TZVP level of theory.
         B3LYP/def2TZVP transition state geometries are shown.
         }
    \label{fig:catpes}
\end{figure*}

The reaction energy profile
shown in Figure~\ref{fig:catpes}
depicts
the activation energy calculated
at the BP86/def2SVP level
to be 25.0\kcm,
while B3LYP/def2SVP predicts a barrier of 31.3\kcm. 
When the larger def2TZVP basis set is employed with the B3LYP functional,
the barrier increases slightly to 34.4\kcm.
IRC analysis confirms the proper connection between the precursor and
the Ru-dihydride/formaldehyde intermediate.
The observed trend in activation energies can be explained by
DFT functional and basis set effects. Generalized gradient
approximation (GGA) functionals like BP86 often underestimate
activation barriers. This happens especially for reactions that
involve significant charge redistribution because they lack exact
exchange contributions\cite{perdew1996generalized}.
In contrast, hybrid functionals such as B3LYP include a portion
of Hartree-Fock exchange. This addition improves the description
of transition states that involve bond cleavage and formation,
particularly in proton-coupled hydride transfer processes\cite{becke1993density}.
As a result, the marginally increased barrier forecasted
by B3LYP corresponds to its better treatment of the balance between
electron localization and delocalization in these mechanisms.
The rise in barrier height observed when transitioning
from def2SVP to def2TZVP illustrates the effect of employing
a larger basis set.\\
 A larger basis set offers a better description of the electron density,
 especially in areas with metal-hydride bonding and charge separation.
 This usually decreases the error from an incomplete basis set and
 can stabilize ground states compared to transition states,
 leading to a slight increase in calculated
 activation energies\cite{weigend2005balanced}. Such effects of the
 basis set have been widely observed in DFT studies of homogeneous catalysis,
 including ruthenium-mediated dehydrogenation reactions\cite{zhao2008density}.
Despite these quantitative differences, all three levels
of theory predict activation barriers within a relatively narrow
range of about 25 to 34\kcm. This shows that
the mechanistic conclusions are consistent, regardless of the
computational approach.
This consistency across methods matches well with
earlier computational studies on ruthenium-catalyzed methanol
dehydrogenation, where a similar sensitivity to DFT functional choice
was noted without changing the overall mechanistic picture\cite{yang2010mechanism}.

\subsection{Methanediol formation and subsequent dehydrogenation to formic Acid}
\begin{figure}
    \centering
     \includegraphics[width=0.47\textwidth]{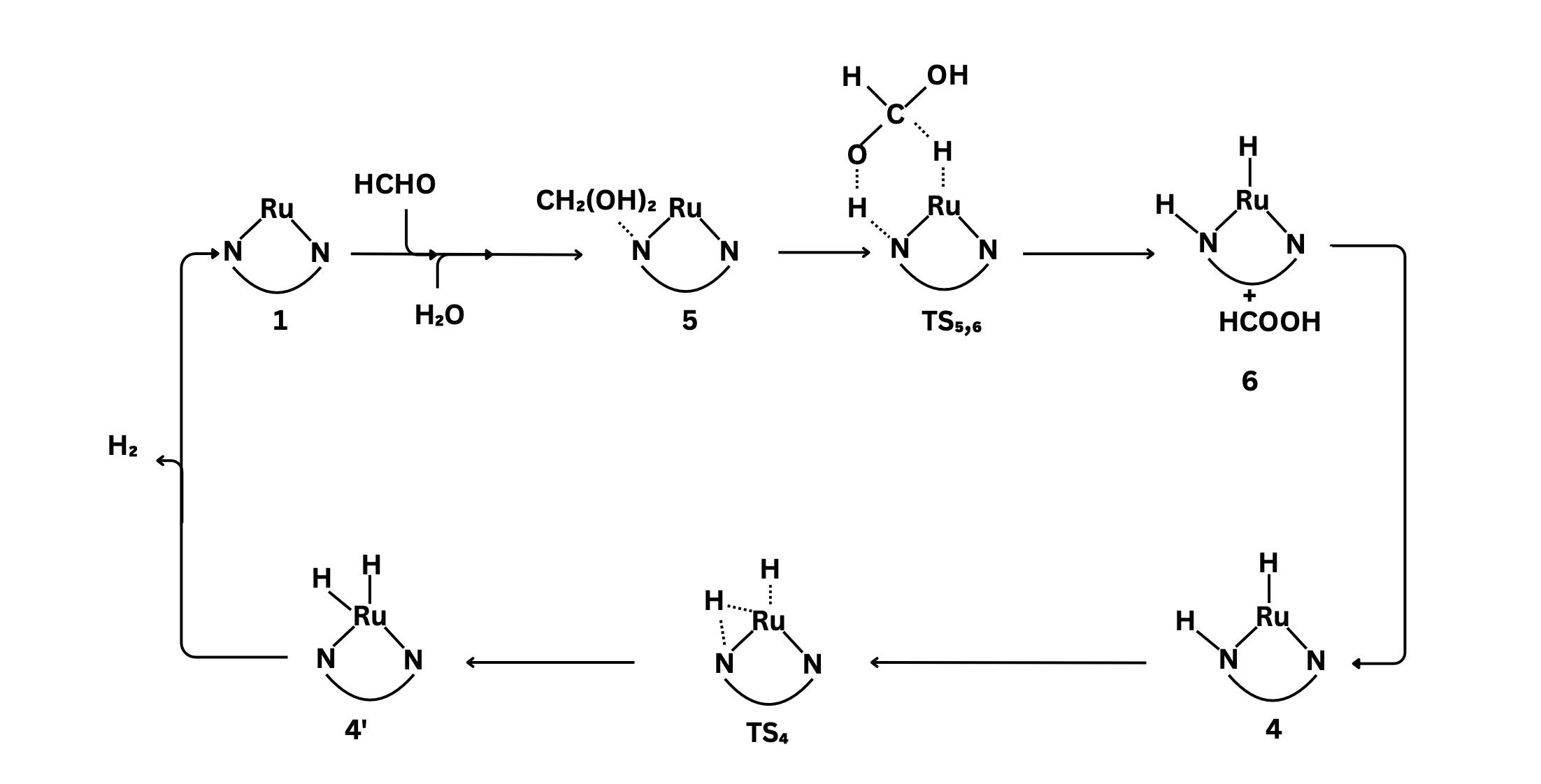}
    \caption{Catalytic cycle 2 for the
             transformation of formaldehyde and water to formic acid,
             highlighting the intermediates and transition states
             responsible for the formation of the second H$_2$ molecule.}
    \label{fig:ts56}
\end{figure}

After the initial hydrogen release, the catalyst \textbf{1}
interacts with formaldehyde, initiating the next dehydrogenation cycle
(see Figure~\ref{fig:ts56}).
In this stage, formaldehyde reacts with water to form a
methanediol intermediate \textbf{5}.
As shown in Figure~\ref{fig:catpes}, the PES clearly
demonstrates a downhill energy profile,
indicating a thermodynamic favorable process.
This intermediate goes through
a concerted process that includes the simultaneous transfer
of a proton to the bipyridyl ligand's nitrogen atom and a hydride
to the ruthenium center through $\mathbf{TS_{5,6}}$ producing
an intermediate \textbf{6}. This cooperative movement facilitates
the oxidation of methanediol to formic acid.

In contrast to the initial methanol activation, this step has a
higher activation barrier.
The transition state $\mathbf{TS_{5,6}}$  is found
at 28.2, 36.5, and 44.9\kcm 
at the BP86/def2SVP, B3LYP/def2SVP, and B3LYP/def2TZVP levels, respectively.
This shows a strong dependency on both the functional and the basis set,
with hybrid functionals and larger basis sets generally
predicting higher barriers.
Despite the differences in values, all methods show the
same qualitative feature: a stabilized intermediate followed
by a
transition state as shown in the potential energy surface,
 in particular, to be identified
 as the rate-limiting transformation stays the same.
The overall downhill trend of the reaction after $\mathbf{TS_{5,6}}$
reflects the thermodynamic force driving the formation of formic acid.

\subsection{Dehydrogenation of formic acid to CO$_2$}
\begin{figure}
    \centering
     \includegraphics[width=0.47\textwidth]{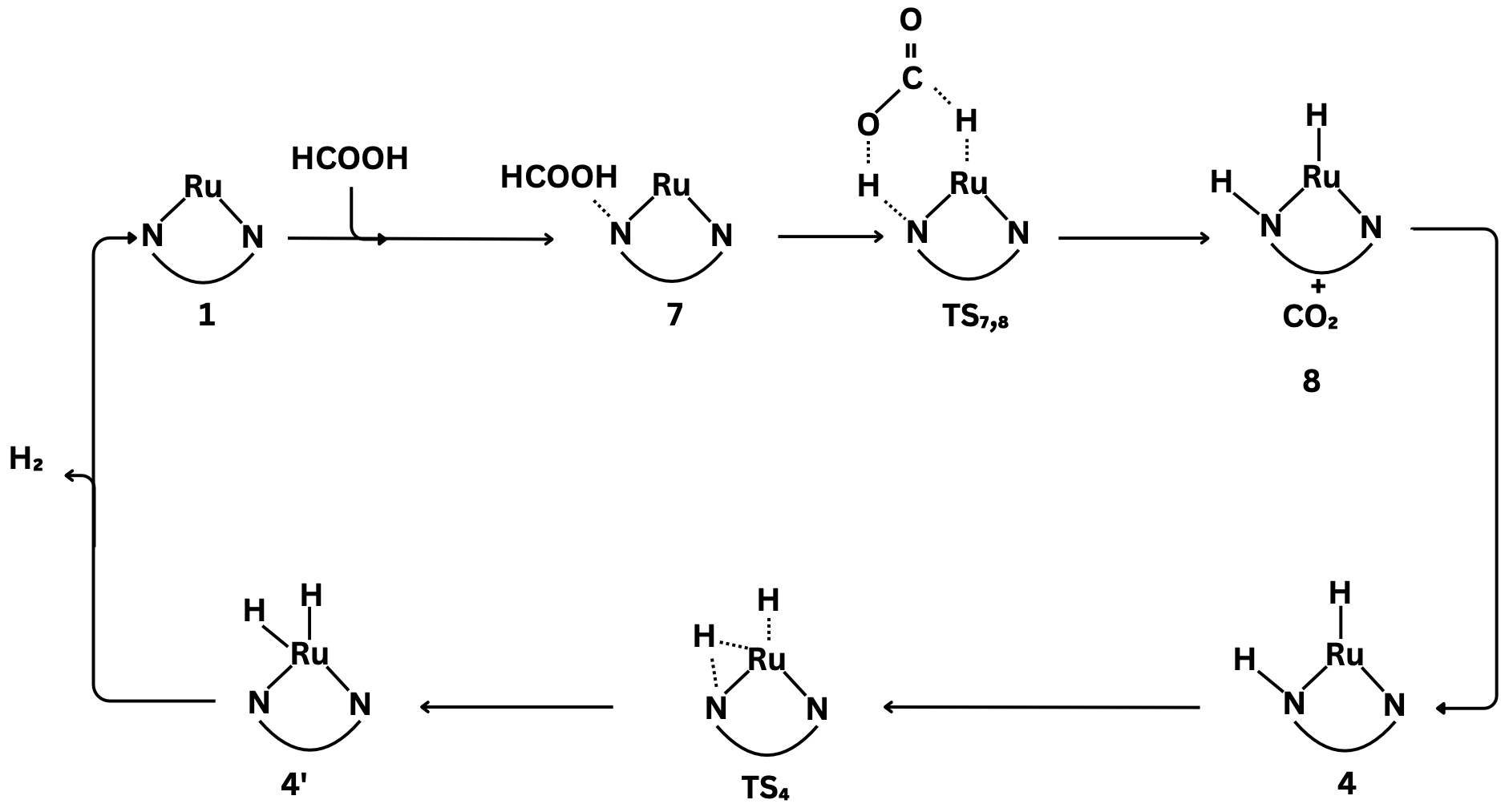}
    \caption{Catalytic cycle 3 for the dehydrogenation
             of formic acid to CO$_2$, showing the intermediates
             and transition states leading to the formation of
             the third H$_2$ molecule.}
    \label{fig:ts78}
\end{figure}

The final step of the catalytic cycle is the dehydrogenation
of formic acid to release CO{$_2$} and production of the third equivalent
of molecular hydrogen. A potential energy profile for this
transformation is shown in Figure \ref{fig:catpes}.
Similar to the earlier steps of the cycle,
this process proceeds
through a concerted mechanism involving proton transfer to the
ligand framework and hydride transfer to the ruthenium center.
The reaction (Figure~\ref{fig:ts78})
starts with the formic acid-bound Ru complex \textbf{7}
in which the substrate stabilizes within the coordination sphere
of this metal center. As the system progresses along the
reaction coordinate, proton transfer to the ligand and
hydride transfer to the metal center occur concurrently.
This structural reorganization leads to the formation of the
transition state $\mathbf{TS_{7,8}}$ associated with hydrogen evolution.
The computed activation barriers are
27.2\kcm(BP86/def2SVP),
35.6\kcm(B3LYP/def2SVP), and
40.9\kcm(B3LYP/def2TZVP).
This value shows that the barrier for this transformation is
intermediate relative to all other dehydrogenation steps in the cycle.
Under base-free conditions, the acceptorless dehydrogenation
of neat methanol to methyl formate has been shown to
exhibit poor reactivity, largely due to the kinetic challenge
of C--H bond activation in the absence of water\cite{luo2021efficient}.

Across all computational methods, the energy barrier profile
follows the trend: 
$\mathrm{TS_{2,3} < TS_{7,8} < TS_{5,6}}$.
In aqueous solution at room temperature, the formation of
methanediol from formaldehyde is exergonic. As a result,
the methanediol-bound Ru complex \textbf{6} formation is spontaneous;
subsequently, the proton-coupled hydride transfer
barrier energy elevated compared to the other two
catalytic cycles.
Overall, methanol activated-Ru complex \textbf{2}
required the least energy, and nearly no sensitivity
towards methods or basis sets used.
Whereas methanediol and formic acid activations occurred
at 28--45\kcm, and 27--41\kcm
for various combinations of DFT functionals with basis sets.
This highlights the key role of the methanol activation step in
initial H$_{2}$ formation; however, the stoichiometric
generation of three equivalents of H$_{2}$ from methanol
appears to depend on methanediol activation to govern overall
catalytic efficiency.

\subsection{H$_2$ release}
\begin{figure}
    \centering
     \includegraphics[width=0.49\textwidth]{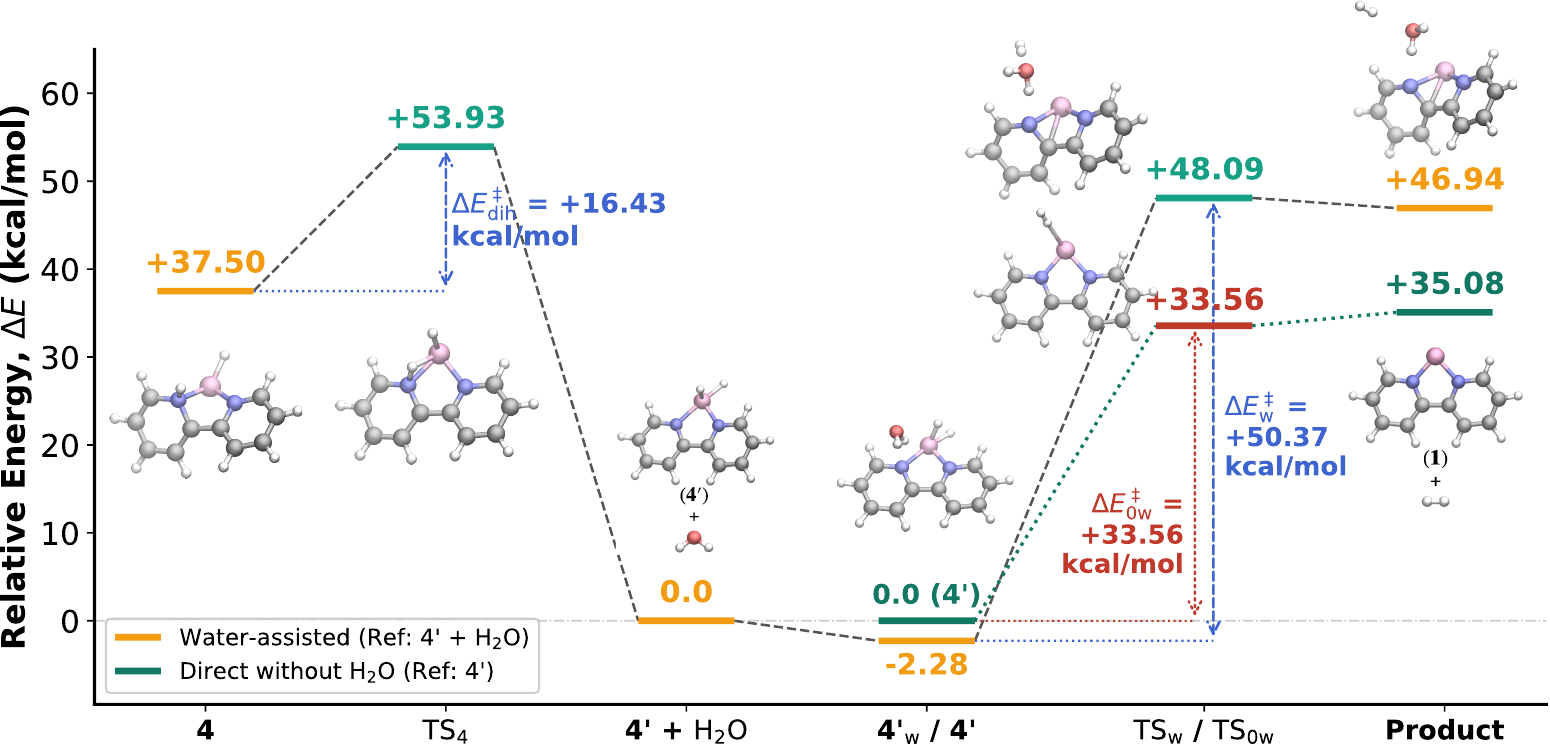}
    \caption{PESs computed at BP86/def2SVP:
    H$_2$ release from intermediate
    \textbf{4} in absence and presence of water.}
    \label{fig:h2elim}
\end{figure}

 Mechanistic pathways shown in Figure~\ref{fig:h2elim}
 are obtained using BP86 method and def2SVP basis set
 for the H$_2$ release without and with the water.
 $\mathbf{TS_{4}}$ connects 
 intermediate Ru--H/N--H complex \textbf{4}
 and Ru-dihydride species with an activation barrier ($\Delta E^{\ddagger}_{\rm dih}$)
 of 16.43\kcm. 
 
The transition state (\textbf{TS$_{\rm 0w}$}) for the direct H$_2$ release
has barrier energy ($\Delta E^{\ddagger}_{\rm 0w}$) of $\sim$34\kcm
relative to the reference \textbf{4$'$}.
\textbf{TS$_{\rm 0w}$} is confirmed as a true
first-order saddle point exhibiting a single imaginary frequency
of --310.6$i$~cm$^{-1}$.
IRC calculations connect the transition state directly
to a weakly bound catalyst$\cdots$H$_2$ adduct.
On the electronic PES, the transition state lies
1.5\kcm below the fully separated
products (catalyst (\textbf{1}) + H$_2$),
whereas on the Gibbs free energy surface it is placed
3.5\kcm above accounting to a favorable
entropy of H$_2$ release ($T\Delta S = -5.25$\kcm).
The \textbf{TS$_{\rm 0w}$} exhibits two unequal
Ru--H distances (2.21 and 3.00~\AA),
indicating an end-on coordination mode of the departing H$_2$
unit to the Ru center, with an H--H bond distance of 0.79~\AA.

Catalysts of similar family but with pincer systems
\citep{alberico2016unravelling,sinha2018solvent,yang2014mechanistic}
were shown to release H$_2$ with a protic solvent by
mediating proton delivery
to the metal hydride, so that H$_2$ is formed by
proton(solvent)-hydride(Ru) coupling.
Following a similar strategy, we examined whether introducing a single water
molecule into the dihydride complex system
could facilitate H$_2$ release.
Figure~\ref{fig:h2elim} illustrates the PES 
taking the dihydride complex \textbf{4$'$}
as the reference state. Coordination of one H$_2$O molecule
forms an exergonic precursor (\textbf{4$'_{\rm w}$}) lying at --2.28\kcm
relative to \textbf{4$'$} followed by a transition state (\textbf{TS$_{\rm w}$})
located at $\sim$48\kcm.
As a result, \textbf{TS$_{\rm w}$} has a barrier 
($\Delta E^{\ddagger}_{\rm w}$) of $\sim$50\kcm. 
The water molecule resides in the secondary coordination sphere
of the complex without directly interacting with dihydride
yet its presence affects the electronic
environment of the metal center and the ligand enough to
open a pathway for H$_2$ release that the isolated dihydride
does not have. H$_2$ leaves the catalyst through a single
transition state, and the product lies at $\sim$47\kcm.
At the transition state, both hydrogens are being released
from ruthenium as H$_2$ molecule.
The Ru--H distances lengthened from
1.60 \& 1.56~\AA~
in the dihydride to
3.26 \& 3.54~\AA,
and the H--H distance
shortened to 0.78~\AA~ from 2.07~\AA.
The water molecule stays about 2.29~\AA~
away from the departing H$_2$.
The single imaginary frequency, --82.4$i$~cm$^{-1}$,
describes the H$_2$ unit moving away from the metal, and
an intrinsic reaction coordinate calculation connects
this transition state to the dihydride and to the products.

\section*{Conclusions}
In this work, a low-valent ruthenium catalyst containing
a cis-bipyridyl ligand is investigated for the complete
dehydrogenation of methanol to dihydrogen and carbon dioxide.
Presently studied \rubpy catalyst, to the best of our
knowledge, has not previously been explored for this transformation
neither theoretically nor experimentally.
In summary, a detailed mechanistic study of methanol
dehydrogenation is conducted using DFT.
The catalytic cycle consists of three successive dehydrogenation steps.
Each step involves a concerted transfer of protons and hydrides,
supported by the cooperation between the metal and ligand.
The second catalytic cycle, involving methanediol activation,
exhibits the highest energy barrier and is therefore the slowest
step in the process, followed by formic acid activation cycle
and then methanol activation cycle, which has the lowest barrier
amongst the three.
The calculated activation energies depend somewhat on the
choice of DFT functional and basis set, but the overall mechanistic
understanding stays the same across all computational levels.
The stable energetic trends demonstrate the reliability of
the proposed pathway.

NBO analysis shows that, compared to the planar bare catalyst,
substrate coordination establishes critical
stereoelectronic donor-acceptor interactions;
these underlying orbital interactions induce
the planar-to-nonplanar geometry change of
the cis-bipyridyl--Ru core and
activate the bound substrate toward dehydrogenation.
Complementarily, IBO analysis
shows the seamless trajectories
of the localized orbitals across the stationary points,
along the reaction coordinate.

H$_2$ release proceeds in two stages.
After proton/hydride transfer, the Ru--H/N--H intermediate
passes through a transition state
to produce the
Ru-dihydride complex which is the most stable intermediate
along the reaction pathway. Release of H$_2$ from the dihydride is the
challenging step.
While direct H$_2$ release has energy barrier of $\sim$34\kcm,
water mediation resulted in $\sim$50\kcm due to
the loss of planarity of the dihydride complex. 
Thus H$_2$ release turns to be quite demanding step
in the mechanism.

This result has two implications. First,
the Ru(0)--bipyridine framework is theoretically
viable: it is activated by the substrate, and it carries out
the hydrogen-transfer steps with barriers of $\sim$25--45\kcm.
MLC occurs concertedly with the substrate during O--H/C--H cleavage.
Second, the final release of H$_2$ proceeds with high barrier.
Further investigations are required to determine whether H$_2$
release benefits from a solvent-assisted environment
that activates MLC.
We anticipate that these insights will guide both the rational
design of related low-oxidation-state catalysts and
future experimental validation of this system.

\section*{Supplementary Material}
Cartesian coordinates of all optimized structures, total energies,
and imaginary frequencies
are provided.
Animated intrinsic reaction coordinate (IRC) trajectories
showing the evolution of instantaneous intrinsic bond orbitals (IBOs) along
${\mathrm{TS_{2,3}}}$ (Movie S1),
${\mathrm{TS_{5,6}}}$ (Movie S2),
${\mathrm{TS_{7,8}}}$ (Movie S3),
${\mathrm{TS_{4}}}$ (Movie S4),
${\mathrm{TS_{0w}}}$ (Movie S5), and
${\mathrm{TS_{w}}}$ (Movie S6).

\section*{Author contributions}
JR: Calculations; formal analysis; 
writing -- original draft, review and editing.
RB: Calculations; formal analysis;
writing -- original draft, review and editing.
SR: Conceptualization and supervision; calculations; formal analysis;
writing -- original draft, review and editing.

\section*{Conflicts of interest}
There are no conflicts to declare.

\section*{Data availability}
The data supporting the findings of this study are available
within the article and Electronic Supporting Information.

\section*{Acknowledgements}
We thank HPC facilities of
Department of Computer Science and Engineering, Mahindra University.

\bibliographystyle{unsrtnat}
\bibliography{literature}

\begin{thebibliography}{55}
\providecommand{\natexlab}[1]{#1}
\providecommand{\url}[1]{\texttt{#1}}
\expandafter\ifx\csname urlstyle\endcsname\relax
  \providecommand{\doi}[1]{doi: #1}\else
  \providecommand{\doi}{doi: \begingroup \urlstyle{rm}\Url}\fi

\bibitem[Armaroli and Balzani(2011)]{armaroli2011legacy}
Nicola Armaroli and Vincenzo Balzani.
\newblock The legacy of fossil fuels.
\newblock \emph{Chemistry--An Asian Journal}, 6\penalty0 (3):\penalty0
  768--784, 2011.
\newblock URL \url{https://doi.org/10.1002/asia.201000797}.

\bibitem[Change et~al.(2007)]{change2007intergovernmental}
On~Climate Change et~al.
\newblock Intergovernmental panel on climate change.
\newblock \emph{World Meteorological Organization}, 52\penalty0
  (1-43):\penalty0 1, 2007.

\bibitem[Crabtree et~al.(2004)Crabtree, Dresselhaus, and
  Buchanan]{crabtree2004hydrogen}
George~W Crabtree, Mildred~S Dresselhaus, and Michelle~V Buchanan.
\newblock The hydrogen economy.
\newblock \emph{Physics Today}, 57\penalty0 (12):\penalty0 39--44, 2004.
\newblock URL \url{https://doi.org/10.1063/1.1878333}.

\bibitem[Schueth(2011)]{schueth2011chemical}
Ferdi Schueth.
\newblock Chemical compounds for energy storage.
\newblock \emph{Chemie Ingenieur Technik}, 83\penalty0 (11):\penalty0
  1984--1993, 2011.
\newblock URL \url{https://doi.org/10.1002/cite.201100147}.

\bibitem[Crabtree and Dresselha(2005)]{crabtree2005challenges}
George~W Crabtree and Mildred~S Dresselha.
\newblock Challenges for the hydrogen economy.
\newblock \emph{Physics Today, January}, 1, 2005.

\bibitem[Yadav and Xu(2012)]{yadav2012liquid}
Mahendra Yadav and Qiang Xu.
\newblock Liquid-phase chemical hydrogen storage materials.
\newblock \emph{Energy \& Environmental Science}, 5\penalty0 (12):\penalty0
  9698--9725, 2012.
\newblock URL \url{https://doi.org/10.1039/c2ee22937d}.

\bibitem[Olah et~al.(2018)Olah, Goeppert, and Prakash]{olah2018beyond}
George~A Olah, Alain Goeppert, and GK~Surya Prakash.
\newblock \emph{Beyond oil and gas: the methanol economy}.
\newblock John Wiley \& Sons, 2018.

\bibitem[Sen et~al.(2020)Sen, Goeppert, and Prakash]{sen2020carbon}
Raktim Sen, Alain Goeppert, and GK~Surya Prakash.
\newblock Carbon dioxide capture and recycling to methanol: Building a
  carbon-neutral methanol economy.
\newblock \emph{Aldrichimica Acta}, 53:\penalty0 39--56, 2020.

\bibitem[Palo et~al.(2007)Palo, Dagle, and Holladay]{palo2007methanol}
Daniel~R Palo, Robert~A Dagle, and Jamie~D Holladay.
\newblock Methanol steam reforming for hydrogen production.
\newblock \emph{Chemical Reviews}, 107\penalty0 (10):\penalty0 3992--4021,
  2007.
\newblock URL \url{https://doi.org/10.1021/cr050198b}.

\bibitem[Shabaker et~al.(2003)Shabaker, Davda, Huber, Cortright, and
  Dumesic]{shabaker2003aqueous}
JW~Shabaker, RR~Davda, GW~Huber, RD~Cortright, and JA~Dumesic.
\newblock Aqueous-phase reforming of methanol and ethylene glycol over
  alumina-supported platinum catalysts.
\newblock \emph{Journal of Catalysis}, 215\penalty0 (2):\penalty0 344--352,
  2003.
\newblock URL \url{https://doi.org/10.1016/S0021-9517(03)00032-0}.

\bibitem[S{\l}owik et~al.(2024)S{\l}owik, Rotko, Ryczkowski, and
  Greluk]{slowik2024hydrogen}
Grzegorz S{\l}owik, Marek Rotko, Janusz Ryczkowski, and Magdalena Greluk.
\newblock Hydrogen production from methanol steam reforming over fe-modified
  cu/ceo2 catalysts.
\newblock \emph{Molecules}, 29\penalty0 (16):\penalty0 3963, 2024.
\newblock URL \url{https://doi.org/10.3390/molecules29163963}.

\bibitem[Cortright et~al.(2002)Cortright, Davda, and
  Dumesic]{cortright2002hydrogen}
R~Davda Cortright, RR~Davda, and James~A Dumesic.
\newblock Hydrogen from catalytic reforming of biomass-derived hydrocarbons in
  liquid water.
\newblock \emph{Nature}, 418\penalty0 (6901):\penalty0 964--967, 2002.
\newblock URL \url{https://doi.org/10.1038/nature01009}.

\bibitem[Morton and Cole-Hamilton(1988)]{morton1988molecular}
David Morton and David~J Cole-Hamilton.
\newblock Molecular hydrogen complexes in catalysis: highly efficient hydrogen
  production from alcoholic substrates catalysed by ruthenium complexes.
\newblock \emph{Journal of the Chemical Society, Chemical Communications},
  24\penalty0 (17):\penalty0 1154--1156, 1988.
\newblock URL \url{https://doi.org/10.1039/C39880001154}.

\bibitem[Boddien et~al.(2011)Boddien, Mellmann, G{\"a}rtner, Jackstell, Junge,
  Dyson, Laurenczy, Ludwig, and Beller]{boddien2011efficient}
Albert Boddien, D{\"o}rthe Mellmann, Felix G{\"a}rtner, Ralf Jackstell, Henrik
  Junge, Paul~J Dyson, G{\'a}bor Laurenczy, Ralf Ludwig, and Matthias Beller.
\newblock Efficient dehydrogenation of formic acid using an iron catalyst.
\newblock \emph{Science}, 333\penalty0 (6050):\penalty0 1733--1736, 2011.
\newblock URL \url{https://doi.org/10.1126/science.1206613}.

\bibitem[Nielsen et~al.(2011)Nielsen, Kammer, Cozzula, Junge, Gladiali, and
  Beller]{nielsen2011efficient}
Martin Nielsen, Anja Kammer, Daniela Cozzula, Henrik Junge, Serafino Gladiali,
  and Matthias Beller.
\newblock Efficient hydrogen production from alcohols under mild reaction
  conditions.
\newblock \emph{Angewandte Chemie International Edition}, 50\penalty0
  (41):\penalty0 9593--9597, 2011.
\newblock URL \url{https://doi.org/10.1002/anie.201104722}.

\bibitem[K{\"a}{\ss} et~al.(2009)K{\"a}{\ss}, Friedrich, Drees, and
  Schneider]{kass2009ruthenium}
Martina K{\"a}{\ss}, Anja Friedrich, Markus Drees, and Sven Schneider.
\newblock Ruthenium complexes with cooperative pnp ligands: bifunctional
  catalysts for the dehydrogenation of ammonia--borane.
\newblock \emph{Angewandte Chemie International Edition}, 48\penalty0
  (5):\penalty0 905--907, 2009.
\newblock URL \url{https://doi.org/10.1002/anie.200805108}.

\bibitem[Nielsen et~al.(2013)Nielsen, Alberico, Baumann, Drexler, Junge,
  Gladiali, and Beller]{nielsen2013low}
Martin Nielsen, Elisabetta Alberico, Wolfgang Baumann, Hans-Joachim Drexler,
  Henrik Junge, Serafino Gladiali, and Matthias Beller.
\newblock Low-temperature aqueous-phase methanol dehydrogenation to hydrogen
  and carbon dioxide.
\newblock \emph{Nature}, 495\penalty0 (7439):\penalty0 85--89, 2013.
\newblock URL \url{https://doi.org/10.1038/nature11891}.

\bibitem[Navarro et~al.(2007)Navarro, Pena, and Fierro]{navarro2007hydrogen}
Rs~M Navarro, MA~Pena, and JLG Fierro.
\newblock Hydrogen production reactions from carbon feedstocks: fossil fuels
  and biomass.
\newblock \emph{Chemical Reviews}, 107\penalty0 (10):\penalty0 3952--3991,
  2007.
\newblock URL \url{https://doi.org/10.1021/cr0501994}.

\bibitem[Grasemann and Laurenczy(2012)]{grasemann2012formic}
Martin Grasemann and G{\'a}bor Laurenczy.
\newblock Formic acid as a hydrogen source--recent developments and future
  trends.
\newblock \emph{Energy \& Environmental Science}, 5\penalty0 (8):\penalty0
  8171--8181, 2012.
\newblock URL \url{https://doi.org/10.1039/c2ee21928j}.

\bibitem[Alsabeh et~al.(2014)Alsabeh, Mellmann, Junge, and
  Beller]{alsabeh2014ruthenium}
Pamela~G Alsabeh, D{\"o}rthe Mellmann, Henrik Junge, and Matthias Beller.
\newblock Ruthenium-catalyzed hydrogen generation from alcohols and formic
  acid, including ru-pincer-type complexes.
\newblock \emph{Ruthenium in Catalysis}, pages 45--79, 2014.
\newblock URL \url{https://doi.org/10.1007/3418_2014_84}.

\bibitem[Zhang et~al.(2005)Zhang, Leitus, Ben-David, and
  Milstein]{zhang2005facile}
Jing Zhang, Gregory Leitus, Yehoshoa Ben-David, and David Milstein.
\newblock Facile conversion of alcohols into esters and dihydrogen catalyzed by
  new ruthenium complexes.
\newblock \emph{Journal of the American Chemical Society}, 127\penalty0
  (31):\penalty0 10840--10841, 2005.
\newblock URL \url{https://doi.org/10.1021/ja052862b}.

\bibitem[Alberico et~al.(2013)Alberico, Sponholz, Cordes, Nielsen, Drexler,
  Baumann, Junge, and Beller]{alberico2013selective}
Elisabetta Alberico, Peter Sponholz, Christoph Cordes, Martin Nielsen,
  Hans-Joachim Drexler, Wolfgang Baumann, Henrik Junge, and Matthias Beller.
\newblock Selective hydrogen production from methanol with a defined iron
  pincer catalyst under mild conditions.
\newblock \emph{Angewandte Chemie}, 125\penalty0 (52):\penalty0 14412--14416,
  2013.
\newblock URL \url{https://doi.org/10.1002/ange.201307224}.

\bibitem[Prichatz et~al.(2017)Prichatz, Alberico, Baumann, Junge, and
  Beller]{prichatz2017iridium}
Christoph Prichatz, Elisabetta Alberico, Wolfgang Baumann, Henrik Junge, and
  Matthias Beller.
\newblock Iridium--pnp pincer complexes for methanol dehydrogenation at low
  base concentration.
\newblock \emph{ChemCatChem}, 9\penalty0 (11):\penalty0 1891--1896, 2017.
\newblock URL \url{https://doi.org/10.1002/cctc.201700015}.

\bibitem[Rodr{\'\i}guez-Lugo et~al.(2013)Rodr{\'\i}guez-Lugo, Trincado, Vogt,
  Tewes, Santiso-Quinones, and Gr{\"u}tzmacher]{rodriguez2013homogeneous}
Rafael~E Rodr{\'\i}guez-Lugo, M{\'o}nica Trincado, Matthias Vogt, Friederike
  Tewes, Gustavo Santiso-Quinones, and Hansj{\"o}rg Gr{\"u}tzmacher.
\newblock A homogeneous transition metal complex for clean hydrogen production
  from methanol--water mixtures.
\newblock \emph{Nature Chemistry}, 5\penalty0 (4):\penalty0 342--347, 2013.
\newblock URL \url{https://doi.org/10.1038/nchem.1595}.

\bibitem[Sinha et~al.(2018{\natexlab{a}})Sinha, Trincado, Grutzmacher, and
  de~Bruin]{sinha2018dft}
Vivek Sinha, Monica Trincado, Hansjorg Grutzmacher, and Bas de~Bruin.
\newblock {DFT} provides insight into the additive-free conversion of aqueous
  methanol to dihydrogen catalyzed by [ru (trop2dad)]: Importance of the
  (electronic) flexibility of the diazadiene moiety.
\newblock \emph{Journal of the American Chemical Society}, 140\penalty0
  (40):\penalty0 13103--13114, 2018{\natexlab{a}}.
\newblock URL \url{https://doi.org/10.1021/jacs.8b12228}.

\bibitem[de~Zwart et~al.(2022)de~Zwart, Sinha, Trincado, Gr{\"u}tzmacher, and
  de~Bruin]{deZwart2022}
F.~J. de~Zwart, V.~Sinha, M.~Trincado, H.~Gr{\"u}tzmacher, and B.~de~Bruin.
\newblock Computational mechanistic studies of ruthenium catalysed methanol
  dehydrogenation.
\newblock \emph{Dalton Transactions}, 2022.
\newblock URL \url{https://doi.org/10.1039/D1DT04168A}.

\bibitem[Taylor and Kays(2019)]{taylor2019low}
Laurence~J Taylor and Deborah~L Kays.
\newblock Low-coordinate first-row transition metal complexes in catalysis and
  small molecule activation.
\newblock \emph{Dalton Transactions}, 48\penalty0 (33):\penalty0 12365--12381,
  2019.
\newblock URL \url{{https://doi.org/10.1039/c9dt02402f}}.

\bibitem[Power(1989)]{power1989stable}
Philip~P. Power.
\newblock Stable, two-coordinate, open shell (d0—d9) transition metal
  complexes.
\newblock \emph{Comments on Inorganic Chemistry}, 8\penalty0 (5):\penalty0
  177--202, 1989.
\newblock URL \url{https://doi.org/10.1080/02603598908035794}.

\bibitem[Otsuka et~al.(1976)Otsuka, Yoshida, Matsumoto, and
  Nakatsu]{otsuka1976tertiary}
S~Otsuka, T~Yoshida, M~Matsumoto, and K~Nakatsu.
\newblock Bis (tertiary phosphine) palladium (0) and-platinum (0) complexes:
  preparations and crystal and molecular structures.
\newblock \emph{Journal of the American Chemical Society}, 98\penalty0
  (19):\penalty0 5850--5858, 1976.
\newblock URL \url{https://doi.org/10.1021/ja00435a017}.

\bibitem[Arduengo~III et~al.(1994)Arduengo~III, Gamper, Calabrese, and
  Davidson]{arduengo1994low}
Anthony~J Arduengo~III, Siegfried~F Gamper, Joseph~C Calabrese, and Fredric
  Davidson.
\newblock Low-coordinate carbene complexes of nickel (0) and platinum (0).
\newblock \emph{Journal of the American Chemical Society}, 116\penalty0
  (10):\penalty0 4391--4394, 1994.
\newblock URL \url{https://doi.org/10.1021/ja00089a029}.

\bibitem[Casnati and Werncke(2025)]{casnati2025linear}
Alessandra Casnati and C~Gunnar Werncke.
\newblock Linear open-shell 3d-metal silylamides--a versatile tool in
  coordination chemistry.
\newblock \emph{Chemical Communications}, 61\penalty0 (75):\penalty0
  14324--14339, 2025.
\newblock URL \url{https://doi.org/10.1039/d5cc02761f}.

\bibitem[Landaeta et~al.(2024)Landaeta, Horsley~Downie, and
  Wolf]{landaeta2024low}
Vanessa~R Landaeta, Thomas~M Horsley~Downie, and Robert Wolf.
\newblock Low-valent transition metalate anions in synthesis, small molecule
  activation, and catalysis.
\newblock \emph{Chemical Reviews}, 124\penalty0 (4):\penalty0 1323--1463, 2024.
\newblock URL \url{https://doi.org/10.1021/acs.chemrev.3c00121}.

\bibitem[Sinha et~al.(2018{\natexlab{b}})Sinha, Govindarajan, de~Bruin, and
  Meijer]{sinha2018solvent}
Vivek Sinha, Nitish Govindarajan, Bas de~Bruin, and Evert~Jan Meijer.
\newblock How solvent affects c--h activation and hydrogen production pathways
  in homogeneous ru-catalyzed methanol dehydrogenation reactions.
\newblock \emph{ACS Catalysis}, 8\penalty0 (8):\penalty0 6908,
  2018{\natexlab{b}}.
\newblock URL \url{https://doi.org/10.1021/acscatal.8b01177}.

\bibitem[Fogler et~al.(2013)Fogler, Iron, Zhang, Ben-David, Diskin-Posner,
  Leitus, Shimon, and Milstein]{fogler2013ru}
Eran Fogler, Mark~A Iron, Jing Zhang, Yehoshoa Ben-David, Yael Diskin-Posner,
  Gregory Leitus, Linda~JW Shimon, and David Milstein.
\newblock Ru (0) and ru (ii) nitrosyl pincer complexes: Structure, reactivity,
  and catalytic activity.
\newblock \emph{Inorganic Chemistry}, 52\penalty0 (19):\penalty0 11469--11479,
  2013.
\newblock URL \url{https://doi.org/10.1021/ic401780p}.

\bibitem[Frisch et~al.(2016)Frisch, Trucks, Schlegel, Scuseria, Robb,
  Cheeseman, Scalmani, Barone, Petersson, Nakatsuji, Li, Caricato, Marenich,
  Bloino, Janesko, Gomperts, Mennucci, Hratchian, Ortiz, Izmaylov, Sonnenberg,
  Williams-Young, Ding, Lipparini, Egidi, Goings, Peng, Petrone, Henderson,
  Ranasinghe, Zakrzewski, Gao, Rega, Zheng, Liang, Hada, Ehara, Toyota, Fukuda,
  Hasegawa, Ishida, Nakajima, Honda, Kitao, Nakai, Vreven, Throssell,
  Montgomery, Peralta, Ogliaro, Bearpark, Heyd, Brothers, Kudin, Staroverov,
  Keith, Kobayashi, Normand, Raghavachari, Rendell, Burant, Iyengar, Tomasi,
  Cossi, Millam, Klene, Adamo, Cammi, Ochterski, Martin, Morokuma, Farkas,
  Foresman, and Fox]{g16}
M.~J. Frisch, G.~W. Trucks, H.~B. Schlegel, G.~E. Scuseria, M.~A. Robb, J.~R.
  Cheeseman, G.~Scalmani, V.~Barone, G.~A. Petersson, H.~Nakatsuji, X.~Li,
  M.~Caricato, A.~V. Marenich, J.~Bloino, B.~G. Janesko, R.~Gomperts,
  B.~Mennucci, H.~P. Hratchian, J.~V. Ortiz, A.~F. Izmaylov, J.~L. Sonnenberg,
  D.~Williams-Young, F.~Ding, F.~Lipparini, F.~Egidi, J.~Goings, B.~Peng,
  A.~Petrone, T.~Henderson, D.~Ranasinghe, V.~G. Zakrzewski, J.~Gao, N.~Rega,
  G.~Zheng, W.~Liang, M.~Hada, M.~Ehara, K.~Toyota, R.~Fukuda, J.~Hasegawa,
  M.~Ishida, T.~Nakajima, Y.~Honda, O.~Kitao, H.~Nakai, T.~Vreven,
  K.~Throssell, J.~A. Montgomery, {Jr.}, J.~E. Peralta, F.~Ogliaro, M.~J.
  Bearpark, J.~J. Heyd, E.~N. Brothers, K.~N. Kudin, V.~N. Staroverov, T.~A.
  Keith, R.~Kobayashi, J.~Normand, K.~Raghavachari, A.~P. Rendell, J.~C.
  Burant, S.~S. Iyengar, J.~Tomasi, M.~Cossi, J.~M. Millam, M.~Klene, C.~Adamo,
  R.~Cammi, J.~W. Ochterski, R.~L. Martin, K.~Morokuma, O.~Farkas, J.~B.
  Foresman, and D.~J. Fox.
\newblock Gaussian˜16 {R}evision {C}.01, 2016.
\newblock Gaussian Inc. Wallingford CT.

\bibitem[Becke(1988)]{becke1988density}
Axel~D Becke.
\newblock Density-functional exchange-energy approximation with correct
  asymptotic behavior.
\newblock \emph{Physical Review A}, 38\penalty0 (6):\penalty0 3098, 1988.
\newblock URL \url{https://doi.org/10.1103/PhysRevA.38.3098}.

\bibitem[Becke(1993)]{becke1993density}
Axel~D Becke.
\newblock Density-functional thermochemistry. iii. the role of exact exchange.
\newblock \emph{The Journal of Chemical Physics}, 98\penalty0 (7):\penalty0
  5648--5652, 1993.
\newblock URL \url{https://doi.org/10.1063/1.464913}.

\bibitem[Weigend and Ahlrichs(2005)]{weigend2005balanced}
Florian Weigend and Reinhart Ahlrichs.
\newblock Balanced basis sets of split valence, triple zeta valence and
  quadruple zeta valence quality for h to rn: Design and assessment of
  accuracy.
\newblock \emph{Physical Chemistry Chemical Physics}, 7\penalty0 (18):\penalty0
  3297--3305, 2005.
\newblock URL \url{https://doi.org/10.1039/b508541a}.

\bibitem[Fukui(1981)]{fukui1981path}
Kenichi Fukui.
\newblock The path of chemical reactions-the irc approach.
\newblock \emph{Accounts of Chemical Research}, 14\penalty0 (12):\penalty0
  363--368, 1981.
\newblock URL \url{https://doi.org/10.1142/2731}.

\bibitem[Reed et~al.(1985)Reed, Weinstock, and Weinhold]{reed1985natural}
Alan~E Reed, Robert~B Weinstock, and Frank Weinhold.
\newblock Natural population analysis.
\newblock \emph{The Journal of Chemical Physics}, 83\penalty0 (2):\penalty0
  735--746, 1985.
\newblock URL \url{https://doi.org/10.1063/1.449486}.

\bibitem[Knizia(2013)]{knizia2013intrinsic}
G~Knizia.
\newblock Intrinsic atomic orbitals: An unbiased bridge between quantum theory
  and chemical concepts.
\newblock \emph{Journal of Chemical Theory and Computation}, 9\penalty0
  (11):\penalty0 4834--4843, 2013.
\newblock URL \url{https://doi.org/10.1021/ct400687b}.

\bibitem[Reed et~al.(1988)Reed, Curtiss, and Weinhold]{reed1988intermolecular}
Alan~E Reed, Larry~A Curtiss, and Frank Weinhold.
\newblock Intermolecular interactions from a natural bond orbital,
  donor-acceptor viewpoint.
\newblock \emph{Chemical Reviews}, 88\penalty0 (6):\penalty0 899--926, 1988.
\newblock URL \url{https://doi.org/10.1021/cr00088a005}.

\bibitem[Kaes et~al.(2000)Kaes, Katz, and Hosseini]{kaes2000bipyridine}
Christian Kaes, Alexander Katz, and Mir~Wais Hosseini.
\newblock Bipyridine: the most widely used ligand. a review of molecules
  comprising at least two 2, 2 ‘-bipyridine units.
\newblock \emph{Chemical Reviews}, 100\penalty0 (10):\penalty0 3553--3590,
  2000.
\newblock URL \url{https://doi.org/10.1021/cr990376z}.

\bibitem[Budweg et~al.(2020)Budweg, Junge, and Beller]{budweg2020catalytic}
Svenja Budweg, Kathrin Junge, and Matthias Beller.
\newblock Catalytic oxidations by dehydrogenation of alkanes, alcohols and
  amines with defined (non)-noble metal pincer complexes.
\newblock \emph{Catalysis Science \& Technology}, 10\penalty0 (12):\penalty0
  3825--3842, 2020.
\newblock URL \url{https://doi.org/10.1039/d0cy00699h}.

\bibitem[Garg et~al.(2024)Garg, Poli, and Sundararaju]{garg2024mechanistic}
Nidhi Garg, Rinaldo Poli, and Basker Sundararaju.
\newblock Mechanistic insights of the ir-bipyridonate catalyzed aqueous
  methanol dehydrogenation and transfer dehydrogenation to acetophenone:
  Experimental and dft study.
\newblock \emph{European Journal of Inorganic Chemistry}, 27\penalty0
  (13):\penalty0 e202300744, 2024.
\newblock URL \url{https://doi.org/10.1002/ejic.202300744}.

\bibitem[Czaikowski et~al.(2024)Czaikowski, Anferov, and
  Anderson]{czaikowski2024metal}
Maia~E Czaikowski, Sophie~W Anferov, and John~S Anderson.
\newblock Metal-ligand cooperativity in chemical electrosynthesis.
\newblock \emph{Chem Catalysis}, 4\penalty0 (3), 2024.
\newblock URL \url{https://doi.org/10.1016/j.checat.2024.100922}.

\bibitem[Khusnutdinova and Milstein(2015)]{khusnutdinova2015metal}
Julia~R Khusnutdinova and David Milstein.
\newblock Metal--ligand cooperation.
\newblock \emph{Angewandte Chemie International Edition}, 54\penalty0
  (42):\penalty0 12236--12273, 2015.
\newblock URL \url{https://doi.org/10.1002/anie.201503873}.

\bibitem[Barrios-Francisco et~al.(2013)Barrios-Francisco, Balaraman,
  Diskin-Posner, Leitus, Shimon, and Milstein]{barrios2013pnn}
Rigoberto Barrios-Francisco, Ekambaram Balaraman, Yael Diskin-Posner, Gregory
  Leitus, Linda~JW Shimon, and David Milstein.
\newblock Pnn ruthenium pincer complexes based on phosphinated 2,
  2'-dipyridinemethane and 2, 2'-oxobispyridine. metal--ligand cooperation in
  cyclometalation and catalysis.
\newblock \emph{Organometallics}, 32\penalty0 (10):\penalty0 2973--2982, 2013.
\newblock URL \url{https://doi.org/10.1021/om400194w}.

\bibitem[Rauch et~al.(2020)Rauch, Kar, Kumar, Avram, Shimon, and
  Milstein]{rauch2020metal}
Michael Rauch, Sayan Kar, Amit Kumar, Liat Avram, Linda~JW Shimon, and David
  Milstein.
\newblock Metal--ligand cooperation facilitates bond activation and catalytic
  hydrogenation with zinc pincer complexes.
\newblock \emph{Journal of the American Chemical Society}, 142\penalty0
  (34):\penalty0 14513--14521, 2020.
\newblock URL \url{https://doi.org/10.1021/jacs.0c05500}.

\bibitem[Perdew et~al.(1996)Perdew, Burke, and
  Ernzerhof]{perdew1996generalized}
John~P Perdew, Kieron Burke, and Matthias Ernzerhof.
\newblock Generalized gradient approximation made simple.
\newblock \emph{Physical Review Letters}, 77\penalty0 (18):\penalty0 3865,
  1996.
\newblock URL \url{https://doi.org/10.1103/PhysRevLett.77.3865}.

\bibitem[Zhao and Truhlar(2008)]{zhao2008density}
Yan Zhao and Donald~G Truhlar.
\newblock Density functionals with broad applicability in chemistry.
\newblock \emph{Accounts of Chemical Research}, 41\penalty0 (2):\penalty0
  157--167, 2008.
\newblock URL \url{https://doi.org/10.1021/ar700111a}.

\bibitem[Yang and Hall(2010)]{yang2010mechanism}
Xinzheng Yang and Michael~B Hall.
\newblock Mechanism of water splitting and oxygen- oxygen bond formation by a
  mononuclear ruthenium complex.
\newblock \emph{Journal of the American Chemical Society}, 132\penalty0
  (1):\penalty0 120--130, 2010.
\newblock URL \url{https://doi.org/10.1021/ja9041065}.

\bibitem[Luo et~al.(2021)Luo, Kar, Rauch, Montag, Ben-David, and
  Milstein]{luo2021efficient}
Jie Luo, Sayan Kar, Michael Rauch, Michael Montag, Yehoshoa Ben-David, and
  David Milstein.
\newblock Efficient base-free aqueous reforming of methanol homogeneously
  catalyzed by ruthenium exhibiting a remarkable acceleration by added
  catalytic thiol.
\newblock \emph{Journal of the American Chemical Society}, 143\penalty0
  (41):\penalty0 17284--17291, 2021.
\newblock URL \url{https://doi.org/10.1021/jacs.1c09007}.

\bibitem[Alberico et~al.(2016)Alberico, Lennox, Vogt, Jiao, Baumann, Drexler,
  Nielsen, Spannenberg, Checinski, Junge, et~al.]{alberico2016unravelling}
Elisabetta Alberico, Alastair~JJ Lennox, Lydia~K Vogt, Haijun Jiao, Wolfgang
  Baumann, Hans-Joachim Drexler, Martin Nielsen, Anke Spannenberg, Marek~P
  Checinski, Henrik Junge, et~al.
\newblock Unravelling the mechanism of basic aqueous methanol dehydrogenation
  catalyzed by ru--pnp pincer complexes.
\newblock \emph{Journal of the American Chemical Society}, 138\penalty0
  (45):\penalty0 14890--14904, 2016.
\newblock URL \url{https://doi.org/10.1021/jacs.6b05692}.

\bibitem[Yang(2014)]{yang2014mechanistic}
Xinzheng Yang.
\newblock Mechanistic insights into ruthenium-catalyzed production of h2 and
  co2 from methanol and water: a dft study.
\newblock \emph{ACS Catalysis}, 4\penalty0 (4):\penalty0 1129--1133, 2014.
\newblock URL \url{https://doi.org/10.1021/cs500061u}.

\end{thebibliography}
\end{document}